\documentclass[conference,10pt]{IEEEtran}
\IEEEoverridecommandlockouts
\usepackage{amsmath,amssymb,amsthm}
\usepackage{graphicx}
\usepackage{booktabs}
\usepackage{multirow}
\usepackage{array}
\usepackage{cite}
\usepackage{xcolor}
\usepackage{colortbl}
\usepackage{pdfpages}
\usepackage{algorithm}
\usepackage{algpseudocode}
\usepackage{tikz}
\usetikzlibrary{positioning,arrows.meta,fit,backgrounds}
\usepackage[hidelinks]{hyperref}

\definecolor{oursblue}{HTML}{3B63F3}
\definecolor{ourstint}{HTML}{EEF2FF}
\definecolor{reach}{HTML}{FDE6E6}
\newcommand{\win}[1]{\textcolor{oursblue}{\textbf{#1}}}

\newif\ifdraftnotes
\draftnotesfalse

\newtheorem{proposition}{Proposition}

\newcommand{\spx}{\textsc{SPX}}
\newcommand{\R}{\mathbb{R}}
\newcommand{\vecy}{\boldsymbol{y}}
\newcommand{\vecv}{\boldsymbol{v}}
\newcommand{\veci}{\boldsymbol{i}}
\newcommand{\vecxi}{\boldsymbol{\xi}}
\newcommand{\veceta}{\boldsymbol{\eta}}

\begin{document}

\title{SPX: Shared-Pole Exponential Operators for\\GPU-Native Full-Chip Dynamic IR Drop and ECO}

\author{%
\IEEEauthorblockN{Junlang Huang\IEEEauthorrefmark{1}\IEEEauthorrefmark{3}}
\IEEEauthorblockA{\IEEEauthorrefmark{1}Carnegie Mellon University, Pittsburgh, PA, USA\\
\texttt{junlangh@andrew.cmu.edu}}
\and
\IEEEauthorblockN{Hao Chen\IEEEauthorrefmark{2}\IEEEauthorrefmark{3}}
\IEEEauthorblockA{\IEEEauthorrefmark{2}Zhejiang University, Hangzhou, China\\
\texttt{chenh677@zju.edu.cn}}
\thanks{\IEEEauthorrefmark{3}These authors contributed equally to this work.}}

\maketitle

\begin{abstract}
Dynamic IR-drop analysis is still a time-stepping computation: a backward-Euler or trapezoidal
transient performs thousands of dependent sparse triangular solves, which neither scales on GPUs
nor amortizes across the many runs of an ECO loop. We observe that the power delivery network
is a linear time-invariant system whose memory is short compared with a transient and whose
transfer function separates into a few time constants shared by all source--readout pairs.
We present \spx{}, a shared-pole exponential operator that keeps the spatial dimension and
compresses time into a small set of real poles. Each current source carries one scalar state per
pole that is propagated in closed form between waveform breakpoints; all readouts then follow
from dense, batched matrix products, with no sparse solve at run time and constant time depth.
Making this representation work on real grids requires three numerical ingredients: poles fitted
by vector fitting on imaginary-axis samples, an orthonormal state basis that removes the
cancellation between near-collinear pole states, and block low-rank storage with a
derived FP16/FP32 precision rule. ECOs are handled by exact low-rank corrections at the frequency
samples. On twelve designs from 51\,k to 2.66\,M nodes, including the IBM RLC grids, and against
fifteen baseline solvers and two commercial tools at their standard settings, \spx{} on one
GPU computes a full-chip transient in 24\,ms--1.3\,s with 0.005--9\,\textmu V maximum error.
It is 5--71$\times$ faster than a sparse direct GPU solver and 6.6--315$\times$ faster than a
multi-threaded CPU trapezoidal solver, while being 2--7{,}400$\times$ more accurate than both.
The only baseline that reaches its accuracy is 226--25{,}930$\times$ slower. In 90-ECO sessions,
incremental \spx{} passes every ECO on 8 of the 12 designs (80--96\% on the rest) and is
61--3{,}825$\times$ faster than the fastest baseline that passes all of them.
\end{abstract}

\section{Introduction}

Power integrity is now a first-order constraint in advanced nodes. Supply voltages below
0.8\,V leave a few tens of millivolts of noise margin, and dynamic voltage droop (DvD) feeds
directly into cell delay, so IR-drop analysis is no longer a one-time signoff check but a step
inside the optimization loop: power-grid synthesis, decap placement, cell sizing and
timing--IR co-optimization all ask the same question many times on almost the same
network~\cite{hu2026ireco,lin2026irplace,ho2019incpird}. Each question is a full-chip transient.

The standard way to answer it has not changed in decades. The power delivery network (PDN) is
written as $C\dot{\vecv}+G\vecv=-B\veci(t)$, discretized with backward Euler (BE) or the
trapezoidal rule (TR), and stepped forward with a sparse factorization of $G+C/h$. A
580\,ps transient at the 0.5\,ps step of an ASAP7 design is 1{,}160 dependent pairs of forward and
backward sparse triangular solves. Three decades of work have reduced the cost per step---preconditioned
iterative solvers, multigrid~\cite{feng2011gpu}, model order reduction (MOR)~\cite{odabasioglu1998prima,li2008etbr,wang2000eks}, matrix exponential integrators~\cite{zhuang2014matex,zhuang2016rmatex,zhou2024eipit}, and incremental
methods~\cite{lee2017intrasim,zhao2002hier}---but the computation remains a time-serial chain. That chain is the
reason dynamic IR analysis maps poorly onto GPUs: a sparse triangular solve has a dependency
depth set by the elimination tree, and on an A100 a single step of the GPU sparse triangular
solve takes 6.7\,ms on a 69\,k-node grid, 7--10$\times$ slower than a multi-threaded CPU
solve on the same matrix (Section~\ref{sec:exp:ablation}).

This paper asks whether time stepping is necessary at all. Three physical facts suggest it is
not. (i)~The PDN is linear and time invariant, so every readout is a convolution of the source
currents with an impulse response. (ii)~The response is short: the slowest time constant of
the grids we study is 3.6--28\,ps, far shorter than the transient, so the dependence of a
readout on past inputs is bounded. (iii)~All source--readout pairs share one spectrum, the
eigenvalues of the pencil $(G,C)$; a rational function with a few common poles therefore
approximates every pair at once. Together, these facts let us keep space and compress time:
\begin{equation}
  Z(s)\;=\;L(G+sC)^{-1}B\;\approx\;Z_0+\sum_{p=1}^{P} R_p\left(\frac{1}{1+s\theta_p}-1\right),
  \label{eq:intro}
\end{equation}
with $P=14$--19 real time constants $\theta_p$ and dense residue matrices $R_p$ from sources to
readouts. Each source then needs only $P$ scalar states, which can be advanced \emph{exactly}
between waveform breakpoints, and all readouts at all time samples follow from one batched dense
matrix product. The time-serial sparse solve disappears; what remains is the operation GPUs are
built for.

\begin{figure}[t]
\centering
\includegraphics[width=\linewidth]{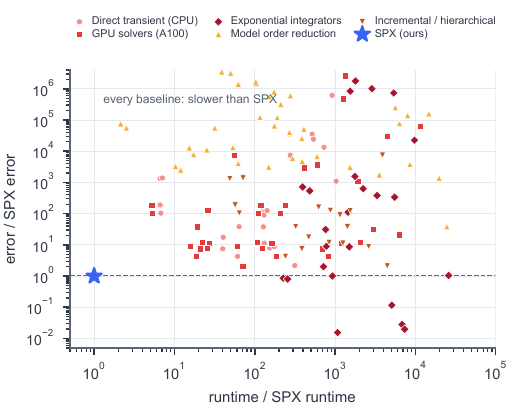}
\caption{Every baseline on every design, relative to \spx{} on the same design (star at
$(1,1)$). Horizontal: runtime ratio; vertical: maximum-error ratio against the reference
solution. No point lies left of the vertical line. The points below the horizontal line are
R-MATEX at $\varepsilon=10^{-6}$ (226--25{,}930$\times$ slower). Data:
Table~\ref{tab:mainA} and Appendix~\ref{app:full}.}
\label{fig:pareto}
\end{figure}

The representation in~\eqref{eq:intro} is not new in isolation. Pole--residue fitting is the
workhorse of power-system and package macromodeling~\cite{gustavsen1999vf,gustavsen2006relaxed,grivet2016passive},
real poles shared by all ports were used to reduce RC interconnect two decades ago~\cite{kerns1997pact}, the diagonal
state-space form is the core of recent sequence models~\cite{gu2022s4d,smith2023s5,dao2024mamba2}, and convolution with
precomputed impulse responses was proposed for power grids two decades ago~\cite{pant2004stochastic}.
What has kept it out of full-chip IR analysis is numerics: with $10^4$--$10^5$ ports, the residue
matrices are large and, as we show, severely ill-conditioned. A straightforward implementation
built from real-axis samples loses accuracy by $330\times$ on a 1\,M-node grid; the same model
in the natural pole-state basis amplifies compression error by $717$--$2{,}110\times$ and fails
by millivolts. The contribution of this paper is a construction that makes the representation
accurate, compact and fast on industrial-size grids, and an incremental update for ECOs.
Concretely:

\begin{itemize}
\item \textbf{Representation (Section~\ref{sec:rep}).} We formulate dynamic IR drop as a
shared-pole exponential operator (\spx{}) with closed-form per-source state propagation for
piecewise-linear currents, prove that the time depth of the computation is independent of the
number of time steps, and bound its error by a single scalar fitting error.
\item \textbf{Robust construction (Section~\ref{sec:build}).} Poles are found by real vector
fitting on imaginary-axis samples; the state is expressed in an orthonormal basis obtained by
FP64 tall-skinny QR; residues are stored as block low-rank tiles with a precision rule, derived
from an FP16 error model, that keeps only the dominant one to three terms in FP32. A one-pass
builder with supernodal multi-right-hand-side solves constructs the operator for a 1\,M-node grid
in under four minutes on 16 cores.
\item \textbf{ECO (Section~\ref{sec:eco}).} PDN and cell edits are absorbed by exact
Woodbury corrections at the frequency samples, applied as low-rank GEMMs without recompressing
the base operator.
\item \textbf{Evaluation (Section~\ref{sec:exp}).} On twelve designs (ASAP7, Nangate45 and
SKY130 layouts up to 2.66\,M nodes, and the five transient IBM RLC grids) we compare against
fifteen published methods and two commercial tools, each at its standard configuration.
Fig.~\ref{fig:pareto} summarizes the outcome: no baseline is faster than \spx{} on any design,
and the only one that is as accurate is 226--25{,}930$\times$ slower.
\end{itemize}

\section{Problem and background}
\label{sec:bg}

\subsection{PDN model and readouts}
A PDN with $N$ nodes, $J$ current sources (cell supply and ground pins) and package connections is
modeled by modified nodal analysis,
\begin{equation}
  C\dot{\vecv}(t)+G\vecv(t)=-B\veci(t)+\boldsymbol{b}_s V_{dd},
  \label{eq:mna}
\end{equation}
where $G$ and $C$ are symmetric positive (semi)definite for RC grids and $B\in\{0,\pm1\}^{N\times J}$
maps sources to nodes. RLC grids such as the IBM benchmarks~\cite{nassif2008benchmarks,li2012tau} add inductor currents to
the state; Section~\ref{sec:rlc} treats them. What the downstream consumer reads is not $\vecv$
but a small set of linear functionals $\vecy=L\vecv\in\R^M$: the rail droop $v_{ss}-v_{dd}$ at
every cell, or at the cells of interest, from which the DvD map $\max_t y_c(t)$ and the effective
supply voltages used in delay calculation are formed. By superposition,
\begin{equation}
\begin{aligned}
  \vecy(t)&=\vecy_{\mathrm{DC}}+\int_0^{t} H(t-\tau)\,\veci(\tau)\,d\tau,\\
  H(t)&=L\,e^{-C^{-1}Gt}C^{-1}B,
\end{aligned}
  \label{eq:conv}
\end{equation}
whose Laplace transform is the transfer matrix $Z(s)=L(G+sC)^{-1}B$, $M\times J$.

\subsection{Why time stepping is the bottleneck}
BE and TR replace the convolution by a recursion over $n_t$ steps, each a sparse solve with a
fixed factor. The work per step is $O(\mathrm{nnz}(L_{\mathrm{chol}}))$ and the depth per step is
the height of the elimination tree, so the total depth is $n_t$ times that height. On CPUs
the factor fits in cache and a step is fast; on GPUs the triangular solve is latency bound.
The method families developed to reduce the cost each keep a time-serial core:

\begin{itemize}
\item \emph{Model order reduction} (PRIMA~\cite{odabasioglu1998prima}, EKS~\cite{wang2000eks}, ETBR~\cite{li2008etbr},
varETBR~\cite{li2009varetbr}, parametric MOR~\cite{li2005pmor}) projects the state onto a Krylov or
input-correlated subspace. With $J\approx10^4$--$10^5$ ports, either the reduced order must grow
with the port count (PRIMA needs 197\,GB to 1\,TB on our larger designs) or the projection is
driven by assumed input statistics and loses accuracy on actual switching activity (ETBR and EKS
errors of 2--85\% of the peak droop in our tests).
\item \emph{Exponential integrators} (MATEX~\cite{zhuang2014matex}, R-MATEX~\cite{zhuang2016rmatex},
EI-PIT~\cite{zhou2024eipit}) take large steps with Krylov approximations of $e^{-hC^{-1}G}$. They can be
very accurate (R-MATEX is the most accurate baseline in our study) but each step is a sequence of
sparse solves, and every input breakpoint restarts the Krylov process.
\item \emph{Iterative and GPU solvers} (multigrid~\cite{feng2011gpu}, AMG-PCG~\cite{naumov2015amgx},
IC0-PCG, sparse direct on GPU~\cite{nvidia_cudss}) parallelize within a step but not across steps.
\item \emph{Convolution} with stored impulse responses (IR-CONV~\cite{pant2004stochastic}) removes the
recursion but stores $D$ kernel taps per source--readout pair; at a 0.5\,ps step $D$ is 36--67,
which requires 101\,GB--3.9\,TB in our designs.
\item \emph{Incremental methods} for ECO (InTraSim~\cite{lee2017intrasim}, hierarchical
Zhao02~\cite{zhao2002hier}) reuse factorizations or previous solutions but still re-run a
transient per ECO.
\end{itemize}
Commercial tools~\cite{voltus,redhawksc} follow the same time-stepping core and, for an ECO, re-run
the full dynamic analysis.

\subsection{Three facts we exploit}
\label{sec:facts}
\begin{figure*}[t]
\centering
\includegraphics[width=\linewidth]{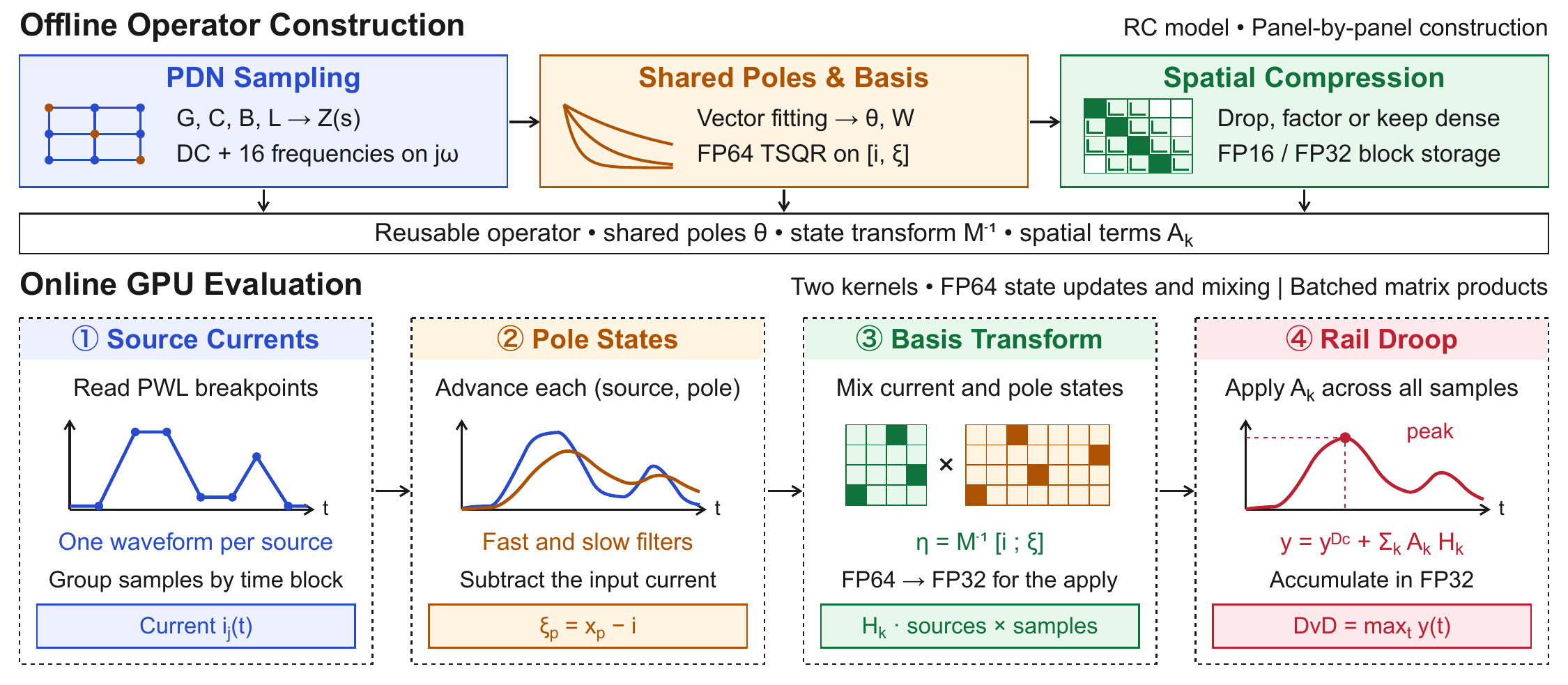}
\caption{\spx{} overview. Offline, the transfer matrix is sampled at DC and 16 imaginary-axis
frequencies, fitted with shared real poles, rotated into an orthonormal state basis, and stored as
block low-rank tiles in mixed precision; the result is a reusable operator (poles $\theta$, state
transform $M^{-1}$, spatial terms $A_k$). Online, two GPU kernels evaluate it: (1)--(3) read the PWL
source currents, advance each source's pole states in closed form and mix them into the orthonormal
basis in FP64; (4) batched matrix products apply the terms $A_k$ to all time samples at once and
return the rail droop and its peak (DvD). ECOs are handled separately (Fig.~\ref{fig:eco}).}
\label{fig:overview}
\end{figure*}

\emph{Linearity:} once currents are given, \eqref{eq:conv} is exact.
\emph{Short memory:} let $\tau_{\max}=1/\lambda_{\min}(G,C)$. Contributions older than
$\tau_{\max}\ln(1/\epsilon)$ are below $\epsilon$; for our grids $\tau_{\max}$ is
3.6\,ps (C1), 10.0\,ps (C2) and 28.5\,ps (C3), against transients of hundreds of
picoseconds.
\emph{Shared spectrum:} with $G\phi_m=\lambda_m C\phi_m$ and $\phi^\top C\phi=I$, every
entry is a Stieltjes function
$Z_{cj}(s)=\sum_m(\ell_c^\top\phi_m)(\phi_m^\top b_j)/(\lambda_m+s)$ with a measure supported on
the same interval $[\lambda_{\min},\lambda_{\max}]$ for all pairs $(c,j)$. A rational
approximation of $1/(\lambda+s)$ that is uniformly good over that interval is therefore good for
every pair simultaneously. Fig.~\ref{fig:overview} shows how \spx{} uses these facts offline and
online.

\begin{figure*}[t]
\centering
\includegraphics[width=\linewidth]{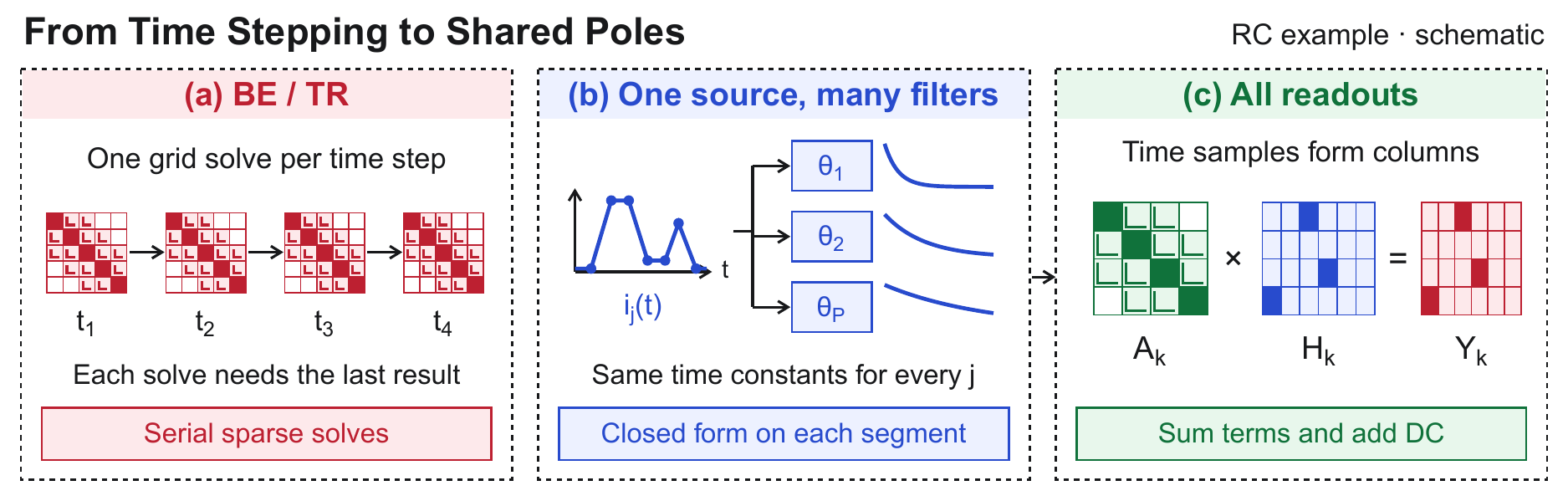}
\caption{From time stepping to shared poles (RC example, schematic). (a) BE and TR solve the full
grid once per time step, and each solve depends on the previous one. (b) In \spx{}, each source
current drives $P$ scalar first-order filters whose time constants $\theta_p$ are the same for every
source and every readout; each filter has a closed form on every PWL segment. (c) Time samples
then become the columns of a right-hand side, and all readouts follow from static matrix products
$A_kH_k$ summed over the terms and added to the DC solution.}
\label{fig:separation}
\end{figure*}

\section{The shared-pole exponential representation}
\label{sec:rep}

\subsection{Separating time from space}
Fix poles $\theta_1<\dots<\theta_P$ (time constants, in ps). We approximate
\begin{equation}
  \frac{\lambda}{\lambda+s}\approx1+\sum_{p=1}^{P}c_p(\lambda)\Bigl(\frac{1}{1+s\theta_p}-1\Bigr),
  \;\lambda\in[\lambda_{\min},\lambda_{\max}],
  \label{eq:scalarfit}
\end{equation}
where the coefficients $c_p(\lambda)$ are obtained by linear least squares on a set of sample
points and are therefore \emph{linear} in the sampled values. Substituting into the modal
expansion and summing over modes gives~\eqref{eq:intro} with
\begin{equation}
  R_p=\sum_{k} W_{pk}\,\bigl(Z(s_k)-Z_0\bigr),\qquad Z_0=Z(0)=LG^{-1}B,
  \label{eq:residue}
\end{equation}
where $s_k$ are the sample points and $W$ is a small $P\times K$ table that is the same for all
pairs. The model matches $Z_0$ exactly at DC, so static IR drop is reproduced exactly. In the
time domain,
\begin{equation}
\begin{aligned}
  \vecy(t)&=\vecy_{\mathrm{DC}}+Z_0\,\veci(t)+\textstyle\sum_{p=1}^{P}R_p\,\vecxi_p(t),\\
  \vecxi_p&=\bigl(\tfrac{1}{\theta_p}e^{-t/\theta_p}\bigr)\star\veci-\veci .
\end{aligned}
  \label{eq:time}
\end{equation}
The \emph{time} part is $P$ independent scalar first-order filters per source with no spatial
coupling. The \emph{space} part is $P+1$ static matrices with no time recursion. All time samples
and all batched scenarios become right-hand sides of the same static matrices
(Fig.~\ref{fig:separation}).

\subsection{Closed-form state propagation}
Source currents are piecewise linear (PWL) between breakpoints. For a filter state
$x=\bigl(\frac{1}{\theta}e^{-t/\theta}\bigr)\star i$ and a segment $[a,b]$ of length $\Delta$ with
start value $i_a$ and slope $g$,
\begin{equation}
  x(b)=e^{-\Delta/\theta}x(a)+\bigl(1-e^{-\Delta/\theta}\bigr)i_a
       +g\bigl(\Delta-\theta(1-e^{-\Delta/\theta})\bigr),
  \label{eq:prop}
\end{equation}
which is exact: there is no time-discretization error, the state can be evaluated at any instant
(not only on a grid), and the result does not depend on the step $h$. For a uniform readout grid,
\eqref{eq:prop} becomes a linear recurrence with constant coefficients, which is an associative
scan; for sparse events it is a direct sum over the few breakpoints within the memory window.

\begin{proposition}[Constant time depth]
\label{prop:depth}
For an RC PDN and inputs with bounded support, the readouts $\vecy(t_n)$, $n=1..n_t$, can be
computed to relative accuracy $\epsilon$ by an algorithm whose dependency depth is independent of
$n_t$: one direct sum per state over the breakpoints in $[t_n-\theta_P\ln(1/\epsilon),t_n]$ and one
matrix product. The exact computation ($\epsilon=0$) has depth $O(\log n_t)$ by a parallel scan.
\end{proposition}
\begin{proof}[Proof sketch]
Each $\xi_{p,j}(t_n)$ depends only on source $j$ and, up to $\epsilon$, only on breakpoints within
$\theta_p\ln(1/\epsilon)$ of $t_n$, so all $(p,j,n)$ are independent. The readout is a sum over
$(p,j)$, a reduction of depth $O(\log PJ)$. The recurrence~\eqref{eq:prop} is affine with
coefficients that compose associatively, so a prefix scan gives the exact states in
$O(\log n_t)$ depth.
\end{proof}
BE, in contrast, is an implicit first-order recurrence; every step depends on the previous one,
and within a step the triangular solve has depth equal to the elimination-tree height. Even with
time-window parallelism, which is valid because of the short memory, its depth on a GPU is at least
$(n_t/W+H)$ times that height for $W$ windows with $H$ halo steps.

\subsection{Error}
Let $\varepsilon_P$ be the uniform relative error of~\eqref{eq:scalarfit} over the spectrum and the
input bandwidth. Because the same coefficients are used for all pairs, for every readout $c$,
\begin{equation}
  |y_c(t)-\hat y_c(t)|\;\le\;\varepsilon_P\sum_j\|\mu_{cj}\|_{\mathrm{TV}}\,\|i_j\|_\infty,
  \label{eq:bound}
\end{equation}
where $\mu_{cj}$ is the spectral measure of $Z_{cj}$; for droop, which is dominated by same-sign
contributions, the right-hand side is about $\varepsilon_P$ times the static droop. For a single mode
with a 6\,ps current edge, $\varepsilon_P$ is 0.064\% at $P=8$, whereas the BE discretization error
at $h=0.5$\,ps is 2.05\% pointwise and 1.4\% at the peak. The two errors also differ in kind:
BE lags coherently in every mode, while the fitting error oscillates in $\lambda$ and partially
cancels across modes. On real grids, the error of the uncompressed \spx{} model against the reference
solution is $0.17$\,\textmu V on the 1\,M-node C3 grid
(Section~\ref{sec:exp:ablation}); the error of the deployed operator is dominated by compression,
which we control explicitly.

\section{Building the operator on real grids}
\label{sec:build}

The representation is only useful if $\theta_p$ and $R_p$ can be computed accurately, stored
compactly, and applied in low precision. Each of the three steps has a failure mode that a direct
implementation hits on large grids; we describe the failure and the fix.

\subsection{Poles from imaginary-axis samples}
\label{sec:poles}
\emph{Failure mode.} The obvious samples for a Stieltjes function are real: $Z(\sigma_k)$ for
$\sigma_k>0$ requires only real factorizations of $G+\sigma_kC$ and gives a well-posed
least-squares fit along the real axis. On C3 (1\,M nodes), a 19-pole real-axis fit with
log-spaced poles has a held-out real-axis error of $10^{-4}$ but a time-domain error of
0.052\,mV, worse than the cheap reference, because agreement on the real axis does not control
the frequency response that a fast current edge excites.

\emph{Fix.} We sample on the imaginary axis, $s_k=j\omega_k$, at DC plus $K=16$ log-spaced
frequencies in $[0.002,\,138]$\,rad/ps, and use the real and imaginary parts as $2K$ real
least-squares rows with weights $1/\|Z(j\omega_k)-Z_0\|_F$. The pole count is fixed before fitting
by a log grid on $[0.05\,\mathrm{ps},\tau_{\max}]$ with adjacent ratio at most 1.424, which gives
$P=14$, 16 and 19 for C1--C3; $\tau_{\max}$ is obtained by power iteration on $G^{-1}C$. The poles
are then relocated by real-pole vector fitting~\cite{gustavsen1999vf,gustavsen2006relaxed} (15 iterations, four aggregated
columns, $|\lambda|$ of complex candidates). On C3, imaginary-axis samples with fitted poles reduce
the time-domain error from 0.052\,mV to 0.16\,\textmu V ($330\times$), and fitted poles beat
Zolotarev-optimal~\cite{zolotarev1877} and log-spaced poles by $1.85\times$ and $4.8$--$6.7\times$
respectively at the same $P$. A frequency-domain bound
$B_c=\frac{1}{\pi}\int\sum_j|\Delta Z_{cj}(j\omega)|\,|\hat I_j(\omega)|\,d\omega$, evaluated on
validation frequencies, upper-bounds the measured error by 5--20$\times$ and is used to select the
model without any reference simulation.

Each frequency sample needs one complex-symmetric factorization of $G+j\omega_kC$. Since
$\mathrm{Re}(G+j\omega C)=G$ is positive definite, an $LL^\top$ factorization without pivoting
exists and all samples share the symbolic analysis of $G$.

\subsection{An orthonormal state basis}
\label{sec:basis}
\begin{figure*}[t]
\centering
\includegraphics[width=\linewidth]{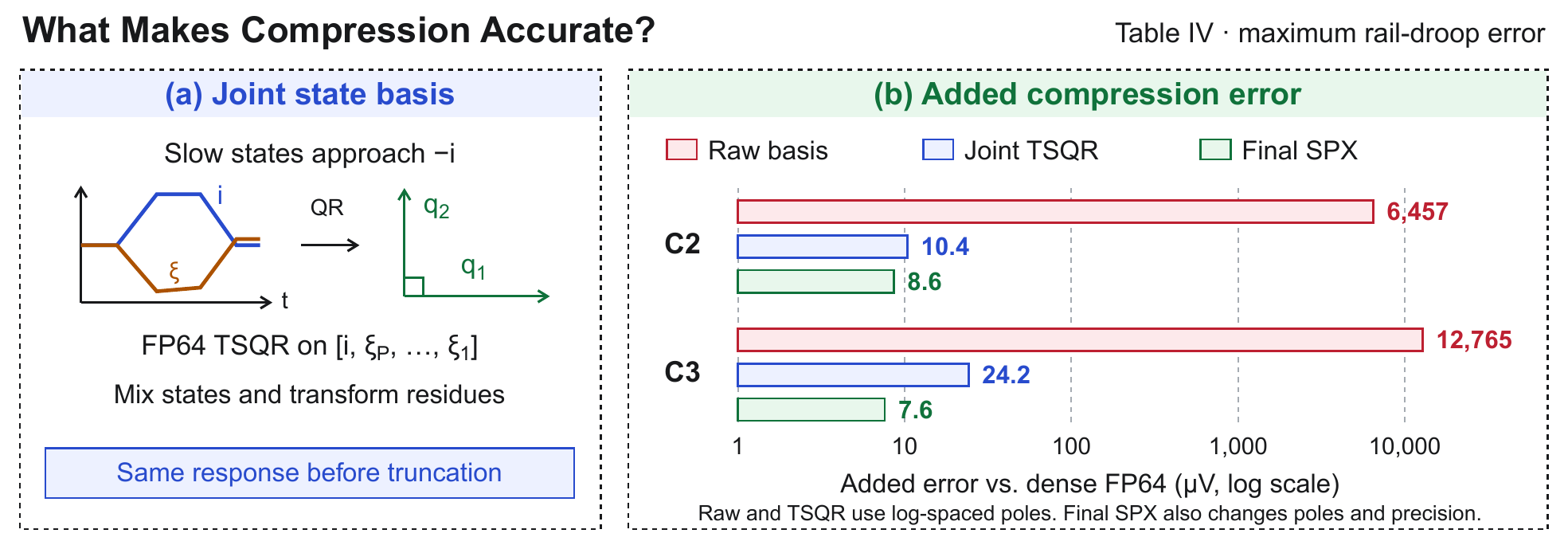}
\caption{What makes compression accurate. (a) Slow pole states approach $-i$, so the raw states
$[i,\xi]$ are nearly collinear; an FP64 TSQR of $[i,\xi_P,\dots,\xi_1]$ mixes them into an orthonormal
basis and transforms the residues accordingly, which leaves the response unchanged before
truncation. (b) Added maximum rail-droop error of the compressed operator against the same operator
stored dense in FP64 (log scale, data from Table~\ref{tab:ablation}). The raw and TSQR bars use
log-spaced poles; the final operator also uses fitted poles and the FP16/FP32 precision rule.}
\label{fig:basis}
\end{figure*}
\emph{Failure mode.} In the basis of~\eqref{eq:time}, residues are large and cancel. For a fast
pole, $\xi_p\approx-\theta_p\,di/dt$, so the fast states of a source are nearly collinear; for a slow
pole, $\xi_p\approx-i$. The least-squares fit then distributes large, opposite-signed residues over
these near-dependent directions: the largest residue block exceeds $\|Z_0\|$ by $717\times$ on C2
and $2{,}110\times$ on C3. Any compression with a threshold relative to the largest block, or any
low-precision storage, is amplified by the same factor. In this basis, compressing C2 and C3 with
the threshold that works on C1 adds 6.5\,mV and 12.8\,mV of error.

\emph{Fix.} We change the basis of the per-source state, not the operator. Let $S$ be the matrix
whose rows are the states $[i,\xi_P,\dots,\xi_1]$ of all sources, sampled under representative
PWL inputs. A tall-skinny QR~\cite{demmel2012tsqr} in FP64, $S=Q_sR_s$, with $i$ first and the poles ordered
from slow to fast, yields a mixing matrix $M$ (Gram--Schmidt order) such that the new states
$\veceta=M^{-1}[\veci;\vecxi]$ are orthonormal over the sample, and the new terms
$A_k=\sum_t M_{tk}\,[Z_0,R_P,\dots,R_1]_t$ have norms that decay quickly. The largest term returns
to $\approx\|Z_0\|$ (proxy 0.996 on both C2 and C3), and trailing terms can be truncated as whole
blocks (Fig.~\ref{fig:basis}). Two details matter. First, forming $S^\top S$ and taking its Cholesky factor fails: the
empirical Gram matrix has condition number $3\times10^{14}$--$7\times10^{18}$, numerically singular
in FP64, whereas TSQR operates on $S$ itself (condition $3.7\times10^{7}$--$6.9\times10^{13}$).
Second, $i$ must be orthogonalized together with the pole states; orthogonalizing $\vecxi$ alone
still leaves a $4\times10^3$--$8\times10^3$ blow-up, because slow states are nearly $-i$. At run time
the states are propagated and mixed in FP64 (entries of $M^{-1}$ reach $10^{16}$); a double-double
check on all 111\,k sources of C3 shows that the effect of FP64 mixing on the readouts is at most
$3\times10^{-9}$\,\textmu V, because the large coefficients multiply terms of tiny norm.

\subsection{Block low-rank storage and a precision rule}
\label{sec:blr}
Each term $A_k\in\R^{M\times J}$ is partitioned by a cluster tree on readouts and sources into tiles
of about $221\times218$ and stored in block low-rank (BLR) form~\cite{amestoy2015blr}: a tile is dropped,
stored as $U V^\top$, or stored dense, according to a global threshold $\tau=\varepsilon\,S_{\mathrm{ref}}$
with $S_{\mathrm{ref}}$ the largest leading singular value over all tiles ($\approx\|Z_0\|$ after the
basis change). The physical reason the tiles are low rank is that the far field of $Z(s)$
propagates through the upper metal mesh, an elliptic operator whose Green function is low rank on
well-separated blocks~\cite{hackbusch1999hmatrix,bebendorf2000aca}, while each rail is a leaky one-dimensional line whose
inverse is exactly semiseparable. The tolerance $\varepsilon$ is chosen per design from a ladder,
as the loosest value whose added error against the same operator stored dense is at most
10.5\,\textmu V ($10^{-5}$ for C1, $2\times10^{-6}$ for C2, $10^{-6}$ for C3).

Tiles are stored in FP16 with a per-tile scale, except for the dominant terms. A first-order model
of FP16 rounding gives an added readout error $e_k\approx u_{16}\,S_k\,c$ for term $k$ with
leading singular value $S_k$, where $u_{16}=2^{-11}$ and $c$ is calibrated on two designs. Requiring
the largest FP16 term to contribute at most 5\,\textmu V gives the rule: \emph{store term $k$ in
FP32 iff $S_k/S_{\mathrm{ref}}\ge s^\star=0.037$}. The rule selects terms $\{0,1,2\}$ on C1 and
$\{0,1\}$ on C2 and C3, and the selection is unchanged for $s^\star$ within a factor of about two.
Accumulation is FP32; states and mixing are FP64. We do not use TF32: its 10-bit mantissa produces
90\,\textmu V errors on C1, compared with 0.33\,\textmu V for FP32.

The resulting device operator is 0.36\,GB (C1, all 14{,}151 cell rails), 0.59\,GB (C2) and 0.97\,GB
(C3), compared with 14.2\,GB for the dense FP32 operator on C1, and the added error is 5.9, 8.6 and
7.6\,\textmu V; for C4 and C6--C8 the operator is 0.47--0.94\,GB.

\subsection{One-pass construction}
\label{sec:onepass}
A direct construction would form all $P+1$ dense terms and compress them afterwards, writing
14--73\,GB of intermediates. We instead build the operator panel by panel:
\begin{enumerate}
\item Factor $G$ and $G+j\omega_kC$, $k=1..16$, with one symbolic analysis (CHOLMOD supernodal
$LL^\top$~\cite{chen2008cholmod}, METIS ordering).
\item Choose the solve side by reciprocity: solve for readout rows ($L^\top$, adjoint) if $M\le J$,
otherwise for source columns.
\item For each panel of the chosen side (one BLR cluster), solve for all samples with a
supernodal multi-right-hand-side solver that restricts the forward pass to the ancestors of the
right-hand-side support; combine the samples into the $P+1$ terms with one DGEMM (the fit table
composed with the basis change); compress all BLR tiles of the panel immediately.
\end{enumerate}
The solver reaches 25\,\textmu s per real right-hand side and 75--82\,\textmu s per complex one on
16 cores, 118--146\,\textmu s for CHOLMOD's own multi-RHS solve and 3.4\,ms for multi-threaded
PARDISO. The builder never materializes a dense term. Randomized sketching and adaptive cross
approximation did not help: near-field tiles are close to full rank (rank 123--139 of 221 at
$10^{-2}$ relative accuracy) and the readout side is already smaller than any sketch.

\subsection{RLC grids}
\label{sec:rlc}
With package or grid inductance the spectrum leaves the real axis and real poles fail: on ibmpg
24 real poles leave 0.95\,mV of error. For RLC grids we use complex-conjugate pole pairs from vector
fitting on $j\omega$ samples (6--7 pairs), augmented with 8 log-spaced fast real poles, which a decap
ECO needs when it shifts the fast part of the spectrum. On ibmpg2t--6t the maximum error is
0.005--1.6\,\textmu V against 1--3\,mV for BE and 1--37\,\textmu V for TR.

\section{GPU evaluation}
\label{sec:gpu}
Algorithm~\ref{alg:online} lists the online computation. Its two kernels are an element-wise
FP64 state kernel (one thread per source and pole, scanning its breakpoints) and the BLR
apply, $\vecy\mathrel{+}=\sum_k U_{k}(V_{k}^\top H_k)$ over tiles, where $H_k$ holds the
FP32-rounded states of term $k$ for all time samples of the block. Time samples and batched
scenarios form the right-hand-side dimension of the GEMM, which sets its arithmetic intensity:
with $N$ right-hand-side columns, the intensity of an FP32 tile apply is about $N/2$ flop/byte,
so the apply is compute bound on an A100 from $N\approx20$. Time is processed in blocks; across
blocks only the $P$ states per source are carried, multiplied by $e^{-\Delta/\theta_p}$.
Absolute times are kept in FP64 and block-relative times in FP32.

\begin{algorithm}[t]
\caption{Online \spx{} evaluation (one transient, or a batch of scenarios)}
\label{alg:online}
\begin{algorithmic}[1]
\Require PWL source currents $\{i_j\}$; poles $\{\theta_p\}$; mixing $M^{-1}$; BLR terms $\{A_k\}$
\For{each time block $\mathcal{T}_b$} \Comment{blocks are independent given carried states}
  \State \textbf{(FP64)} advance $x_{p,j}$ over the breakpoints in $\mathcal{T}_b$ by~\eqref{eq:prop};
         sample $\xi_{p,j}=x_{p,j}-i_j$ at $t\in\mathcal{T}_b$
  \State \textbf{(FP64)} $\eta_{k,j}(t)\gets\sum_t (M^{-1})_{kt}\,[i_j,\xi_{P,j},\dots,\xi_{1,j}]_t$; round to FP32
  \State \textbf{(FP16/FP32 tiles, FP32 accumulate)} $\vecy(\mathcal{T}_b)\gets\vecy_{\mathrm{DC}}+\sum_k A_k\,\veceta_k(\mathcal{T}_b)$
\EndFor
\State \Return $\vecy$; DvD $=\max_t \vecy(t)$ per readout
\end{algorithmic}
\end{algorithm}

On C1--C3 the state kernel dominates (30, 344 and 644\,ms of the 48, 410 and 802\,ms total on
an RTX~5090, whose FP64 rate is a small fraction of its FP32 rate); on the A100, with full-rate FP64, the totals are
58\,ms, 0.34\,s and 0.78\,s, of which the state kernel takes 56--58\% on C2 and C3. Device memory
including the per-run states is 4.1--31\,GB; the operator itself is 0.36--0.97\,GB on all designs.

\section{Incremental ECO}
\label{sec:eco}
An ECO changes the PDN ($\Delta G$, $\Delta C$ on $k$ branch ports collected in an incidence matrix
$U$), the sources ($\Delta B$, $\Delta\veci$), or the readouts ($\Delta L$). Two properties of the
representation make ECOs cheap. First, the pole states depend only on $\veci$ and $\theta_p$, not on
$G$, $C$, $B$ or $L$, so a PDN edit never recomputes states. Second, by~\eqref{eq:residue}, every
term is a \emph{fixed linear combination of the frequency samples}, so it suffices to update the
samples.

\begin{figure*}[t]
\centering
\includegraphics[width=\linewidth]{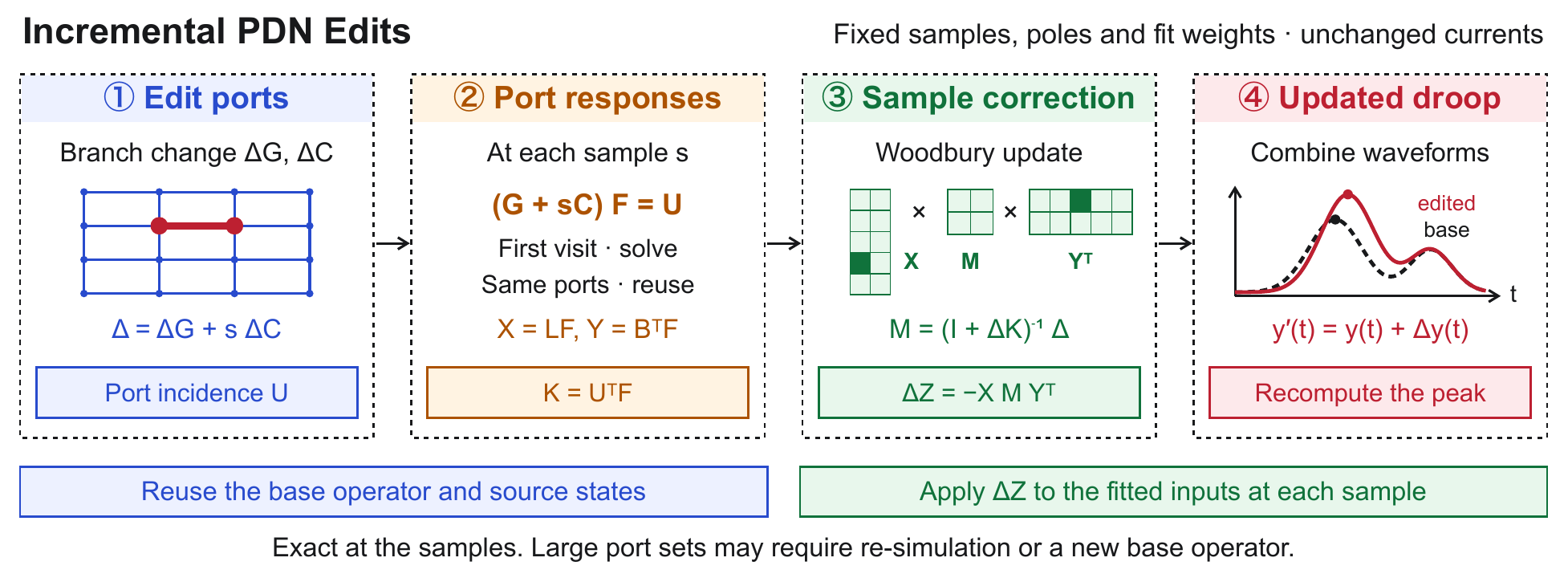}
\caption{Incremental PDN edits. Samples, poles, fit weights and the source states of the base
operator are kept fixed. (1) A branch change $\Delta G,\Delta C$ defines the edit ports $U$. (2) At
each sample $s$, the port responses $F=(G+sC)^{-1}U$ are solved on first use and reused for later
ECOs on the same ports, giving $X=LF$, $Y=B^\top F$ and $K=U^\top F$. (3) A Woodbury update gives
the exact sample correction $\Delta Z=-XMY^\top$ with $M=(I+\Delta K)^{-1}\Delta$. (4) The correction
is applied to the fitted inputs at each sample and added to the base droop, and the peak is
recomputed. The update is exact at the samples; large port sets fall back to re-simulation or a new
base operator (Section~\ref{sec:eco:escalate}).}
\label{fig:eco}
\end{figure*}

\subsection{Woodbury at each sample}
Let $A_k=G+s_kC$ and $A'_k=A_k+U\Delta_kU^\top$ with $\Delta_k=\Delta G+s_k\Delta C$. With
$X_k=LA_k^{-1}U$, $Y_k=B^\top A_k^{-1}U$ and $K_k=U^\top A_k^{-1}U$,
\begin{equation}
  Z'(s_k)=Z(s_k)-X_k M_k Y_k^\top,\qquad M_k=(I+\Delta_kK_k)^{-1}\Delta_k .
  \label{eq:woodbury}
\end{equation}
The form of $M_k$ needs no $\Delta_k^{-1}$, so it is valid for singular updates such as a pure
capacitance change at DC. Substituting into~\eqref{eq:residue} gives exact rank-$\le(K+1)k$
corrections to every term, $R'_p=R_p-\sum_k W_{pk}X_kM_kY_k^\top$, and to $Z_0$. Equivalently, in
\emph{sample form} the readout is $\vecy=\mathrm{Re}\sum_k Z(s_k)\boldsymbol{u}_k(t)$ with inputs
$\boldsymbol{u}_k$ obtained from the pole states by the fixed fit table, and the ECO adds
$\Delta\vecy=-\mathrm{Re}\sum_k X_kM_k\bigl(Y_k^\top\boldsymbol{u}_k\bigr)$: a small GEMM chain (Fig.~\ref{fig:eco}) whose
inner factor $Y_k^\top\boldsymbol{u}_k$ touches only the sources coupled to the ECO ports.
Source edits reuse the same factors: a changed current at an existing tap changes only that
source's states; a new tap costs one solve per sample unless it coincides with a port. The base
operator is read-only and is never recompressed.

\begin{proposition}[Increment equals rebuild]
If the fit map (samples $s_k$, poles $\theta_p$ and weights) is frozen, the updated operator
equals the operator rebuilt from scratch on the modified design, up to round-off.
\end{proposition}
The proof is linearity of~\eqref{eq:residue} in the samples together with the exactness
of~\eqref{eq:woodbury}. Measured, the difference is at most $1.75\times10^{-13}$ of the peak
readout on C1 and $1.3\times10^{-14}$ at the sample level on ibmpg2t (RLC). For RC grids the modified
pencil remains symmetric positive definite, so the Stieltjes structure that justifies the shared
poles is preserved. An ECO can lengthen $\tau_{\max}$; the bound
$\tau'_{\max}\le(\tau_{\max}+\lambda_C)/(1-\lambda_G)$, with $\lambda_G,\lambda_C$ the relative sizes
of the conductance and capacitance perturbations, tells when the pole set must be extended. On the
90 C1 test ECOs, via deletions stretch $\tau_{\max}$ from 3.6 to as much as 16\,ps without
measurable loss, and $\kappa(I+\Delta_kK_k)\le13$.

\subsection{Cost: first use and repeats}
The first time a port set is used, \spx{} solves for the $k$ port columns at the $K+1$ samples (one
real and 16 complex factorizations, all precomputed). On the GPU these are batched over samples:
forward substitution runs only along the elimination-tree ancestors of the port support,
back substitution is level scheduled, and the diagonal tiles are pre-inverted, which makes the
solves 12$\times$ faster than the host-side solves they replace. Repeated use of a port set costs only the
correction GEMMs. On the A100 the median per-ECO time on C2 is 113\,ms for first use and 1.3\,ms
for repeats. When all quantities needed are bilinear forms $\boldsymbol{a}^\top A_k^{-1}\boldsymbol{b}$,
the factorization $PA_kP^\top=LL^\top$ gives $\boldsymbol{a}^\top A_k^{-1}\boldsymbol{b}=(L^{-1}P\boldsymbol{a})^\top(L^{-1}P\boldsymbol{b})$:
a forward solve that reads 3.5--10\% of the factor and no back solve. Combined with resident
solutions for the readout rows, this reduces the ibmpg2t ECO session from 940\,s to 4.5\,s on one
CPU thread; ECOs that only change currents need no solve at all. The trick requires the sources to
aggregate into a few timing classes, as in the IBM grids; for per-cell waveforms (C2) the resident
data would be terabytes, so we do not use it there.

\subsection{Accumulation and escalation}
\label{sec:eco:escalate}
Successive ECOs are handled as one Woodbury update on the union of their port sets, which is exact
for the accumulated design. When the union becomes large, the correction is folded into the
compressed base by formatted addition and rounding, without sparse solves: 4.8--82\,s for 2--66 port
blocks on C1, adding at most 0.33\,\textmu V; with the one-pass builder of
Section~\ref{sec:onepass}, a full rebuild (68\,s on C1) is an equally valid choice for large unions. Edits that touch thousands of nodes, such as thinning an $8\,\mu$m M2 region, remain
exact but cost 94--292\,s, slower than a 1.1--1.5\,s re-simulation; randomized sketching of the
update failed (33\% error) because its spectrum decays slowly. Above about 500 port nodes we
therefore escalate to a re-simulation or a background re-anchor.

\section{Experiments}
\label{sec:exp}

\subsection{Setup}
\label{sec:exp:setup}
\emph{Designs.} Table~\ref{tab:designs} lists the twelve designs. C1--C3 are routed ASAP7~\cite{clark2016asap7}
implementations of AES, CVA6~\cite{zaruba2019cva6} and SweRV~\cite{swerv} produced with
OpenROAD-flow-scripts~\cite{ajayi2019openroad,orfs}; C4 tiles C2 $2\times2$, with tiles stitched
by M5/M6 straps; C6--C8 are routed Ibex~\cite{ibex} and AES on Nangate45~\cite{nangate45} and a
JPEG encoder on SKY130HD~\cite{sky130}. For these, we extract the PDN from the DEF and LEF:
M1/M2 follow-pin rails with per-cut vias, M5/M6 straps (M4/M7 or met5 on the older nodes), wire
resistance from the technology RC tables, grid capacitance to ground, and cell supply capacitance
from SPICE characterization (estimated by area or input capacitance for uncharacterized masters).
Bumps form an area array on the top metal and connect to an ideal supply through a resistive
package (total 200\,S split over the bumps); no package inductance is modeled. ibmpg2t--6t are the
transient IBM grids~\cite{nassif2008benchmarks,li2012tau} with their native RLC elements and
pulse sources.

\emph{Currents.} Each cell gets a per-instance trapezoidal supply and ground current whose charge
comes from Liberty internal power plus output switching ($\tfrac12 C_LV$), whose arrival comes from
a slew-propagating NLDM timing pass, and whose width is the output slew; clock-network cells switch
every cycle and data cells with activity 0.2. These currents are an estimate, not a gate-level
simulation, but every method receives the identical piecewise-linear waveforms, which is what the
comparison requires.

\emph{Readouts.} \spx{} computes the rail droop at every cell of C1 (14{,}151 rails, both rails each)
and at 4{,}096 cells of C2--C8, chosen to include the highest-current cells and cells on the most
critical paths; ibmpg uses 64 readouts. The baselines solve for all nodes and are scored on the
same readouts. Section~\ref{sec:exp:offline} quantifies how \spx{} cost grows with the readout set.

\emph{Reference and errors.} The reference solution is a Richardson extrapolation of TR at $h/16$
and $h/8$ (C1 $h/32$, $h/16$; C4 $h/8$, $h/4$). Its self-check against the next coarser level is
below 0.05\,\textmu V on C1--C3, 1.3\,\textmu V on C4, 1.6\,\textmu V on C6 and C7, 10.6\,\textmu V on
C8 and about 1\,\textmu V on ibmpg3t; differences below these floors are not meaningful and are
marked as such in Appendix~\ref{app:full}. We report the maximum absolute error over readouts and time
samples; percentages are relative to the peak droop (11.3--342\,mV).

\emph{Baselines.} Every baseline runs once at the standard setting of its paper or manual, fixed
before any result was seen (no per-design tuning): TR and BE at the design step with MKL
PARDISO~\cite{schenk2004pardiso} (6--16 threads); R-MATEX~\cite{zhuang2016rmatex} with
$\varepsilon=10^{-6}$; EI-PIT~\cite{zhou2024eipit} with tolerance $10^{-3}$ on 8 threads;
InTraSim~\cite{lee2017intrasim} with $\varepsilon_r=10^{-3}$\,V; the original parametric
MOR~\cite{li2005pmor} with $k=4$; PRIMA~\cite{odabasioglu1998prima} with two block moments;
ETBR~\cite{li2008etbr} with six samples (and the authors' binary with \texttt{-fast} where it
finishes); EKS~\cite{wang2000eks} with $q=10$; varETBR~\cite{li2009varetbr}; the hierarchical method
of Zhao et al.~\cite{zhao2002hier}; and, on the same A100, cuDSS~\cite{nvidia_cudss} sparse Cholesky
running TR, AmgX~\cite{naumov2015amgx} AMG-PCG with its shipped configuration, IC0-PCG and the
impulse-response convolution of~\cite{pant2004stochastic}. Commercial references are Voltus~23.10
and RedHawk~2021 at their default dynamic settings (Section~\ref{sec:exp:full}).

\emph{Hardware and timing.} \spx{} and the GPU baselines run on an NVIDIA A100-SXM4-80GB; a timing
block is valid only if foreign processes use at most 10\% of the SMs, and the reported time is the
median of the valid rounds (spread $\le$3.4\%). \spx{} time covers state propagation, mixing and the
apply, device synchronized, excluding the offline build (Section~\ref{sec:exp:offline}) and
host readback; baselines are timed the same way. CPU methods run on a dual-socket Intel Xeon Gold 6348
server (56 cores) that was shared with other users, so CPU times may be inflated by background
load; the same-card GPU baselines, which were timed under the stricter rule, are the cleaner speed
comparison. Commercial tools run on an AMD EPYC 9334 server with 8--64 threads.

\begin{table}[t]
\centering
\caption{Benchmarks. $J$: current sources; $h$: design step; $T$: transient length;
$\tau_{\max}$: slowest PDN time constant; $P$: real poles (ibmpg: complex pairs + real poles).}
\label{tab:designs}
\footnotesize\setlength{\tabcolsep}{2.5pt}
\resizebox{\linewidth}{!}{%
\begin{tabular}{@{}llrrrrrr@{}}
\toprule
Design & Tech. & Nodes & $J$ & $h$ (ps) & $T$ (ps) & $\tau_{\max}$ (ps) & $P$\\
\midrule
C1 AES & ASAP7 & 68.9\,k & 13{,}936 & 0.5 & 580 & 3.6 & 14\\
C2 CVA6 & ASAP7 & 666\,k & 97{,}803 & 0.5 & 1{,}110 & 10.0 & 16\\
C3 SweRV & ASAP7 & 1.03\,M & 111{,}027 & 0.5 & 1{,}500 & 28.5 & 19\\
C4 CVA6$\times$4 & ASAP7 & 2.66\,M & 391{,}212 & 0.5 & 1{,}110 & 10.0 & 16\\
\midrule
ibmpg2t & RLC & 164\,k & 36{,}838 & 10 & 10{,}000 & -- & 5--8 + 2--4\\
ibmpg3t & RLC & 1.04\,M & 201\,k & 10 & 10{,}000 & -- & idem\\
ibmpg4t & RLC & 1.21\,M & 266\,k & 10 & 10{,}000 & -- & idem\\
ibmpg5t & RLC & 1.01\,M & 473\,k & 10 & 10{,}000 & -- & idem\\
ibmpg6t & RLC & 1.53\,M & 761\,k & 10 & 10{,}000 & -- & idem\\
\midrule
C6 Ibex & Nangate45 & 51.2\,k & 23{,}408 & 0.5 & 5{,}543 & 14.0 & 17\\
C7 AES & Nangate45 & 56.6\,k & 26{,}829 & 0.5 & 1{,}782 & 14.6 & 18\\
C8 JPEG & SKY130HD & 199\,k & 64{,}120 & 3.5 & 25{,}865 & 4.9 & 14\\
\bottomrule
\end{tabular}}
\end{table}

\begin{table*}[t]
\centering
\caption{Full-chip dynamic IR drop, every method at the standard configuration of its paper or manual. SPX column: wall time on one A100 / maximum rail-droop error against the reference in \textmu V. Baseline cells: runtime $\div$ SPX runtime / error in \textmu V. Shaded: error $\le$ SPX error. OOM: needs more than 100\,GB host or 80\,GB device memory. Remaining columns (PMOR, varETBR, Zhao02, IC0-PCG, IR-CONV, Voltus, RedHawk) are in Table~\ref{tab:fullA} (appendix).}
\label{tab:mainA}
\scriptsize\setlength{\tabcolsep}{2.6pt}
\resizebox{\linewidth}{!}{%
\begin{tabular}{@{}l>{\columncolor{ourstint}}r>{\columncolor{ourstint}}r|rr|rr|rr|r|rrr@{}}
\toprule
 & \multicolumn{2}{c|}{\textbf{SPX (ours)}} & \multicolumn{2}{c|}{CPU direct} & \multicolumn{2}{c|}{GPU (A100)} & \multicolumn{2}{c|}{Exponential} & Incr. & \multicolumn{3}{c}{Model order reduction}\\
Design & time & err & TR h & BE h & cuDSS TR & AmgX & R-MATEX & EI-PIT & InTraSim & PRIMA & ETBR & EKS\\
\midrule
C1 AES & \win{58\,ms} & \win{4.12} & 61$\times$ / 17.6 & 64$\times$ / 158 & 19$\times$ / 17.6 & 185$\times$ / 17.6 & \cellcolor{reach}1{,}074$\times$ / 0.064 & 1{,}450$\times$ / 457 & 241$\times$ / 17.6 & 24{,}623$\times$ / 158 & 3{,}562$\times$ / 7{,}285 & 12$\times$ / 1.0$\cdot$10$^{4}$\\
C2 CVA6 & \win{339\,ms} & \win{6.39} & 131$\times$ / 72.1 & 124$\times$ / 809 & 27$\times$ / 72.1 & 163$\times$ / 72.2 & \cellcolor{reach}6{,}847$\times$ / 0.18 & 2{,}239$\times$ / 4{,}032 & 1{,}251$\times$ / 72.1 & \multicolumn{1}{c}{\footnotesize OOM} & 8{,}555$\times$ / 2.4$\cdot$10$^{4}$ & 25$\times$ / 7.1$\cdot$10$^{4}$\\
C3 SweRV & \win{776\,ms} & \win{5.46} & 110$\times$ / 65.5 & 122$\times$ / 881 & 22$\times$ / 65.5 & 107$\times$ / 66.3 & \cellcolor{reach}5{,}097$\times$ / 0.64 & 1{,}771$\times$ / 8{,}471 & 844$\times$ / 65.5 & \multicolumn{1}{c}{\footnotesize OOM} & 53$\times$ / 7.1$\cdot$10$^{4}$ & 15$\times$ / 7.1$\cdot$10$^{4}$\\
C4 CVA6$\times$4 & \win{1.04\,s} & \win{9.09} & 154$\times$ / 72.1 & 131$\times$ / 820 & 25$\times$ / 72.1 & 125$\times$ / 72.1 & \cellcolor{reach}7{,}364$\times$ / 0.18 & 3{,}346$\times$ / 3{,}464 & \multicolumn{1}{c}{\footnotesize OOM} & \multicolumn{1}{c}{\footnotesize OOM} & 62$\times$ / 3.7$\cdot$10$^{4}$ & 17$\times$ / 7.1$\cdot$10$^{4}$\\
\midrule
ibmpg2t & \win{24\,ms} & \win{0.13} & 175$\times$ / 1.14 & 729$\times$ / 1{,}740 & 61$\times$ / 1.14 & 1{,}917$\times$ / 145 & 762$\times$ / 4.03 & 2{,}879$\times$ / 1.3$\cdot$10$^{5}$ & 2{,}625$\times$ / 1.14 & 105$\times$ / 2.0$\cdot$10$^{5}$ & 5{,}625$\times$ / 3.3$\cdot$10$^{4}$ & 62$\times$ / 1.8$\cdot$10$^{5}$\\
ibmpg3t & \win{94\,ms} & \win{1.60} & 315$\times$ / 3.49 & 1{,}031$\times$ / 1{,}756 & 71$\times$ / 3.36 & 17{,}153$\times$ / diverged & 5{,}513$\times$ / 534 & 9{,}757$\times$ / 3.6$\cdot$10$^{4}$ & 4{,}466$\times$ / 3.38 & 190$\times$ / 1.9$\cdot$10$^{5}$ & 272$\times$ / 5.9$\cdot$10$^{4}$ & 116$\times$ / 1.9$\cdot$10$^{5}$\\
ibmpg4t & \win{126\,ms} & \win{0.005} & 277$\times$ / 37.2 & 921$\times$ / 3{,}086 & 56$\times$ / 37.2 & 11{,}444$\times$ / 309 & 719$\times$ / 0.010 & 5{,}381$\times$ / 3{,}664 & 3{,}897$\times$ / 37.2 & 85$\times$ / 1.5$\cdot$10$^{5}$ & 278$\times$ / 3{,}009 & 103$\times$ / 8{,}425\\
ibmpg5t & \win{208\,ms} & \win{0.028} & 142$\times$ / 3.50 & 519$\times$ / 983 & 26$\times$ / 3.50 & 596$\times$ / 103 & \cellcolor{reach}928$\times$ / 0.028 & 1{,}793$\times$ / 5.0$\cdot$10$^{4}$ & 1{,}543$\times$ / 3.50 & 56$\times$ / 1.8$\cdot$10$^{5}$ & 14{,}745$\times$ / 4{,}415 & 42$\times$ / 1.5$\cdot$10$^{5}$\\
ibmpg6t & \win{360\,ms} & \win{0.048} & 128$\times$ / 1.82 & 539$\times$ / 1{,}169 & 19$\times$ / 1.82 & 417$\times$ / 140 & 781$\times$ / 0.43 & 1{,}544$\times$ / 4.0$\cdot$10$^{4}$ & 1{,}428$\times$ / 1.82 & 50$\times$ / 1.5$\cdot$10$^{5}$ & 8{,}019$\times$ / 6{,}713 & 39$\times$ / 1.7$\cdot$10$^{5}$\\
\midrule
C6 Ibex & \win{1.27\,s} & \win{3.48} & 6.8$\times$ / 360 & 6.6$\times$ / 4{,}603 & 5.3$\times$ / 360 & 111$\times$ / 360 & \cellcolor{reach}226$\times$ / 2.98 & 395$\times$ / 2{,}492 & 64$\times$ / 360 & \multicolumn{1}{c}{\footnotesize budget} & 32$\times$ / 2.0$\cdot$10$^{5}$ & 2.5$\times$ / 2.0$\cdot$10$^{5}$\\
C7 AES & \win{467\,ms} & \win{3.01} & 6.6$\times$ / 572 & 7.1$\times$ / 4{,}177 & 5.2$\times$ / 572 & 119$\times$ / 572 & \cellcolor{reach}257$\times$ / 2.43 & 484$\times$ / 1{,}613 & 57$\times$ / 572 & 19{,}760$\times$ / 4{,}177 & 6{,}351$\times$ / 2.3$\cdot$10$^{5}$ & 2.1$\times$ / 2.3$\cdot$10$^{5}$\\
C8 JPEG & \win{659\,ms} & \win{1.59} & 40$\times$ / 11.9 & 41$\times$ / 27.8 & 21$\times$ / 11.9 & 700$\times$ / 11.9 & \cellcolor{reach}25{,}930$\times$ / 1.66 & 1{,}501$\times$ / 13.7 & 387$\times$ / 11.9 & \multicolumn{1}{c}{\footnotesize OOM} & 149$\times$ / 4{,}932 & 10$\times$ / 5{,}238\\
\bottomrule
\end{tabular}}
\end{table*}

\subsection{Full-chip transient}
\label{sec:exp:full}
Table~\ref{tab:mainA} reports one full-chip transient per design. Three observations stand out.

\emph{\spx{} is the fastest method on every design.} Its A100 runtime is 24\,ms to 1.27\,s. The
fastest baselines are the GPU sparse direct solver running TR (cuDSS, 5.2--71$\times$ slower) and,
on the ASAP7 designs, EKS with a fixed small reduced order (2.1--25$\times$ slower, but with errors of
21--84\% of the peak droop). Multi-threaded CPU TR is 6.6--315$\times$ slower.

\emph{It is also among the most accurate.} Its maximum error is 0.005--9.1\,\textmu V, i.e.\
$3\times10^{-6}$--$1.4\times10^{-2}$\% of the peak droop. Against TR at the design step---the
accuracy level of most signoff flows---\spx{} is 2.2--7{,}440$\times$ more accurate; against BE it is
17--617{,}000$\times$ more accurate. The only baseline that is at least as accurate is R-MATEX with
$\varepsilon=10^{-6}$, on eight of the twelve designs, at 226--25{,}930$\times$ the runtime.

\emph{Many baselines do not run at all at full-chip scale.} PRIMA and parametric MOR need 100\,GB to
2.4\,TB; IR-CONV needs 101\,GB to 3.9\,TB of device memory; AmgX diverges on ibmpg3t.

\emph{Commercial tools.} The two tools cannot be scored on exactly our problem, and we report them
as industrial reference points rather than accuracy tiers. Voltus~23.10~\cite{voltus} imports
arbitrary per-instance current waveforms but only its own Quantus resistances, so we score it on an
R-aligned variant of each design (Quantus resistances, cell capacitance zero) against that variant's
own reference: at its default via clustering its error is 2.9--12\% of the peak droop (1.0\% on C1
with the finest clustering), at 95--829$\times$ the \spx{} time. RedHawk~2021 has no per-instance
waveform import; its static IR agrees with our grid within a median of 0.9--3.7\%, and its
vectorless dynamic run takes 43--1{,}409$\times$ the \spx{} time. Both re-run the full dynamic analysis for
every ECO (Voltus 50--510\,s per ECO, RedHawk 11--313\,s).

\begin{table*}[t]
\centering
\caption{ECO sessions. Each cell: ECOs passed / ECOs tested $\cdot$ total online session time. Pass rule: total error $\le$1\%, ECO-delta error $\le$5\% (10\,\textmu V floor), peak-time shift $\le\max(1\,\mathrm{ps},2h)$. Shaded: passes every tested ECO. Speedup is against the fastest baseline that passes every ECO. Baselines run single-threaded on CPU; SPX-ECO runs on one A100 except C4 (4 CPU threads) and ibmpg (1 CPU thread).}
\label{tab:mainB}
\scriptsize\setlength{\tabcolsep}{2.8pt}
\resizebox{\linewidth}{!}{%
\begin{tabular}{@{}l>{\columncolor{ourstint}}r>{\columncolor{ourstint}}r|rrrrrrrr@{}}
\toprule
Design & \textbf{SPX-ECO} & \textbf{speedup} & FULL-BE & InTraSim & Zhao02 & R-MATEX & PMOR & PRIMA & EKS & ETBR\\
\midrule
C1 AES & \win{90/90\,$\cdot$\,2.14\,s} & \win{336$\times$} & \cellcolor{reach}90/90\,$\cdot$\,720\,s & 29/90\,$\cdot$\,73.6\,s & \cellcolor{reach}90/90\,$\cdot$\,1{,}258\,s & \cellcolor{reach}90/90\,$\cdot$\,9{,}267\,s & \multicolumn{1}{c}{\footnotesize budget} & \cellcolor{reach}30/30\,$\cdot$\,47{,}786\,s & 0/90\,$\cdot$\,44.8\,s & 0/90\,$\cdot$\,219\,s\\
C2 CVA6 & \win{90/90\,$\cdot$\,5.96\,s} & \win{3{,}825$\times$} & \cellcolor{reach}90/90\,$\cdot$\,22{,}797\,s & 74/90\,$\cdot$\,1{,}580\,s & \cellcolor{reach}90/90\,$\cdot$\,33{,}041\,s & \cellcolor{reach}10/10\,$\cdot$\,28{,}501\,s & \multicolumn{1}{c}{\footnotesize OOM} & \multicolumn{1}{c}{\footnotesize OOM} & 0/90\,$\cdot$\,490\,s & 0/90\,$\cdot$\,2{,}314\,s\\
C3 SweRV & \win{86/90\,$\cdot$\,606\,s} & \win{61$\times$} & \cellcolor{reach}90/90\,$\cdot$\,36{,}986\,s & 69/90\,$\cdot$\,3{,}189\,s & \cellcolor{reach}90/90\,$\cdot$\,40{,}338\,s & \cellcolor{reach}10/10\,$\cdot$\,38{,}136\,s & \multicolumn{1}{c}{\footnotesize OOM} & \multicolumn{1}{c}{\footnotesize OOM} & 0/90\,$\cdot$\,869\,s & 0/90\,$\cdot$\,4{,}339\,s\\
C4 CVA6$\times$4 & \win{20/20\,$\cdot$\,164\,s} & \win{105$\times$} & \cellcolor{reach}20/20\,$\cdot$\,17{,}294\,s & \multicolumn{1}{c}{\footnotesize OOM} & \multicolumn{1}{c}{\footnotesize OOM} & \cellcolor{reach}5/5\,$\cdot$\,39{,}146\,s & \multicolumn{1}{c}{\footnotesize OOM} & \multicolumn{1}{c}{\footnotesize OOM} & 0/20\,$\cdot$\,468\,s & 0/20\,$\cdot$\,1{,}674\,s\\
\midrule
ibmpg2t & \win{85/90\,$\cdot$\,4.48\,s} & \win{592$\times$} & \cellcolor{reach}90/90\,$\cdot$\,2{,}654\,s & 20/90\,$\cdot$\,234\,s & \multicolumn{1}{c}{\footnotesize n/a (RC)} & 74/90\,$\cdot$\,2{,}959\,s & 0/90\,$\cdot$\,31.9\,s & 0/90\,$\cdot$\,191\,s & 0/90\,$\cdot$\,147\,s & 0/90\,$\cdot$\,332\,s\\
ibmpg3t & \win{10/10\,$\cdot$\,3.21\,s} & \win{767$\times$} & \cellcolor{reach}10/10\,$\cdot$\,2{,}462\,s & 2/10\,$\cdot$\,129\,s & \multicolumn{1}{c}{\footnotesize n/a (RC)} & \cellcolor{reach}10/10\,$\cdot$\,6{,}745\,s & 0/10\,$\cdot$\,31.7\,s & 0/10\,$\cdot$\,196\,s & 0/10\,$\cdot$\,91.0\,s & 0/10\,$\cdot$\,280\,s\\
ibmpg4t & \win{8/10\,$\cdot$\,4.39\,s} & \win{810$\times$} & \cellcolor{reach}10/10\,$\cdot$\,3{,}556\,s & 3/10\,$\cdot$\,158\,s & \multicolumn{1}{c}{\footnotesize n/a (RC)} & 8/10\,$\cdot$\,1{,}906\,s & 0/10\,$\cdot$\,35.2\,s & 0/10\,$\cdot$\,108\,s & 0/10\,$\cdot$\,117\,s & 0/10\,$\cdot$\,342\,s\\
ibmpg5t & \win{10/10\,$\cdot$\,1.16\,s} & \win{1{,}761$\times$} & \cellcolor{reach}10/10\,$\cdot$\,2{,}042\,s & 5/10\,$\cdot$\,101\,s & \multicolumn{1}{c}{\footnotesize n/a (RC)} & \cellcolor{reach}10/10\,$\cdot$\,2{,}515\,s & 0/10\,$\cdot$\,8.50\,s & 0/10\,$\cdot$\,166\,s & 0/10\,$\cdot$\,71.3\,s & 0/10\,$\cdot$\,161\,s\\
ibmpg6t & \win{10/10\,$\cdot$\,920\,ms} & \win{3{,}796$\times$} & \cellcolor{reach}10/10\,$\cdot$\,3{,}679\,s & 8/10\,$\cdot$\,143\,s & \multicolumn{1}{c}{\footnotesize n/a (RC)} & \cellcolor{reach}10/10\,$\cdot$\,3{,}493\,s & 0/10\,$\cdot$\,46.0\,s & 0/10\,$\cdot$\,261\,s & 0/10\,$\cdot$\,114\,s & 0/10\,$\cdot$\,238\,s\\
\midrule
C6 Ibex & \win{90/90\,$\cdot$\,15.4\,s} & \win{199$\times$} & \cellcolor{reach}90/90\,$\cdot$\,3{,}063\,s & 26/90\,$\cdot$\,437\,s & \cellcolor{reach}90/90\,$\cdot$\,5{,}708\,s & \cellcolor{reach}90/90\,$\cdot$\,27{,}895\,s & \multicolumn{1}{c}{\footnotesize OOM} & \multicolumn{1}{c}{\footnotesize budget} & 0/90\,$\cdot$\,142\,s & 0/90\,$\cdot$\,3{,}570\,s\\
C7 AES & \win{85/90\,$\cdot$\,7.31\,s} & \win{140$\times$} & \cellcolor{reach}90/90\,$\cdot$\,1{,}026\,s & 19/90\,$\cdot$\,171\,s & \cellcolor{reach}90/90\,$\cdot$\,2{,}064\,s & 89/90\,$\cdot$\,12{,}828\,s & \multicolumn{1}{c}{\footnotesize not run} & \multicolumn{1}{c}{\footnotesize not run} & 0/90\,$\cdot$\,52.0\,s & 0/90\,$\cdot$\,735\,s\\
C8 JPEG & \win{10/10\,$\cdot$\,6.81\,s} & \win{162$\times$} & \cellcolor{reach}10/10\,$\cdot$\,1{,}102\,s & 9/10\,$\cdot$\,126\,s & \cellcolor{reach}10/10\,$\cdot$\,2{,}041\,s & \multicolumn{1}{c}{\footnotesize budget} & \multicolumn{1}{c}{\footnotesize OOM} & \multicolumn{1}{c}{\footnotesize OOM} & 0/10\,$\cdot$\,59.8\,s & 0/10\,$\cdot$\,1{,}340\,s\\
\bottomrule
\end{tabular}}
\end{table*}

\subsection{ECO sessions}
\label{sec:exp:eco}
Each session applies 100 ECOs generated with a fixed seed (10 for calibration, 90 for test; 10 or
20 test ECOs on the largest designs and the RLC grids): cell resizing and swaps, buffer insertion,
decap insertion and resizing, via deletion, strap edits and readout moves on the ASAP7 designs;
resizing, cell moves, decap insertion, activity changes, wire widening and deletion, strap and pad
changes on ibmpg. An ECO passes if the total error is at most 1\% of the peak droop, the error of
the ECO-induced change is at most 5\% (with a 10\,\textmu V floor for changes too small to judge),
and the peak time is within $\max(1\,\mathrm{ps},2h)$, judged against BE at $h$ or TR at $h/4$ on the
modified design.

Table~\ref{tab:mainB} shows that incremental \spx{} passes every test ECO on 8 of the 12 designs and
80--96\% on the others, and that its session time is 61--3{,}825$\times$ shorter than that of the fastest
baseline that passes every ECO (FULL-BE re-simulation on 11 designs, R-MATEX on ibmpg6t). The misses
have identifiable causes: on ibmpg2t the five failing decap insertions can only be judged against BE,
whose own delta error is 6.5--9\%, and all five pass against TR at $h/4$; the two ibmpg4t misses are
decap insertions where the fit is ill-conditioned (condition number $1.3\times10^9$, versus
$2$--$5\times10^7$ on the other grids), and R-MATEX fails the same two; the four C3 misses are one site
whose delta error is 5.94\% at an 11.6\,\textmu V change, just above the floor; the five C7 misses
(5.5--12\%) used the older real-axis increment, which we did not re-run with the imaginary-axis
samples that reduce delta errors 15--38$\times$ on C1--C3. Methods that build a projection basis from
the nominal design (PRIMA, EKS, ETBR, varETBR, parametric MOR) either run out of memory or fail the
delta criterion on every ECO, because a local ECO changes the response in directions the basis does
not contain. InTraSim passes 20--90\% of the ECOs at its default tolerance.

Two caveats apply to the ratios. The baselines run on one CPU thread, \spx{} mostly on one A100; on
CPU (7 threads for C3, 4 for C4, 1 for ibmpg) the speedups are 61--3{,}796$\times$. And the
increment versions differ between rows: C2 and C3 use the imaginary-axis samples of the base
operator, C1 and C6--C8 an earlier driver that refits the increment on 11 real-axis samples.

\subsection{Where the accuracy and the size come from}
\label{sec:exp:ablation}
Table~\ref{tab:ablation} isolates the design decisions of Section~\ref{sec:build}.

\begin{table}[t]
\centering
\caption{Ablations. Errors are maximum rail-droop errors. ``Added'' errors are relative to the same
operator stored dense in FP64.}
\label{tab:ablation}
\footnotesize
\setlength{\tabcolsep}{2pt}
\resizebox{\linewidth}{!}{%
\begin{tabular}{@{}p{0.55\linewidth}lr@{}}
\toprule
Variant & Design & Result\\
\midrule
\multicolumn{3}{@{}l}{\emph{Samples and poles (dense model, 64 readouts, vs.\ reference)}}\\
real-axis samples, log poles, $P=19$ & C3 & 52\,\textmu V\\
$j\omega$ samples, Zolotarev poles vs.\ log poles & C3 & 2.6--3.6$\times$ better\\
$j\omega$ samples, VF poles vs.\ Zolotarev & C3 & 1.85$\times$ better\\
\win{$j\omega$ samples, VF poles, $P=19$} & C3 & \win{0.16\,\textmu V}\\
TR at $h$ (for scale) & C3 & 70\,\textmu V\\
\midrule
\multicolumn{3}{@{}l}{\emph{State basis (added compression error; rows 1--3 log-spaced poles)}}\\
pole-state basis $[\veci,\vecxi]$ & C2 / C3 & 6{,}457 / 12{,}765\,\textmu V\\
orthogonalize $\vecxi$ only & C2 / C3 & $4$--$8\times10^3\times$ term blow-up\\
\win{TSQR, $\veci$ first ($\varepsilon=2\cdot10^{-6}$)} & C2 / C3 & \win{10.4 / 24.2\,\textmu V}\\
\win{final operator (VF poles, precision rule)} & C2 / C3 & \win{8.6 / 7.6\,\textmu V}\\
\midrule
\multicolumn{3}{@{}l}{\emph{Storage (C1, all 14{,}151 rails)}}\\
dense FP32 & C1 & 14.21\,GB\\
hierarchical, block-relative $10^{-4}$ & C1 & 1.90\,GB\\
BLR, pole-state basis, FP16 residues & C1 & 0.53\,GB\\
\win{BLR, orthonormal basis, FP16/FP32 rule} & C1 & \win{0.36\,GB}\\
\midrule
\multicolumn{3}{@{}l}{\emph{Precision}}\\
FP16 for term 1 (C3, any $\varepsilon\le10^{-6}$) & C3 & 10.4\,\textmu V floor\\
\win{FP32 iff $S_k/S_{\mathrm{ref}}\ge0.037$} & C3 & \win{7.6\,\textmu V, 0.97\,GB}\\
all FP32 & C3 & 1.57\,GB\\
TF32 GEMM / 3$\times$TF32 / FP32 (added) & C1 & 90 / 2.3 / 0.33\,\textmu V\\
\midrule
\multicolumn{3}{@{}l}{\emph{RLC and high-accuracy option}}\\
real poles only, $P=24$ & ibmpg2t & 950\,\textmu V\\
\win{complex VF pairs + real poles} & ibmpg2t & \win{0.13\,\textmu V}\\
VF poles on an RC grid (option) & C1 & 108--510$\times$ better, 1.9$\times$ storage\\
\midrule
\multicolumn{3}{@{}l}{\emph{Time stepping on the GPU}}\\
BE with GPU sparse triangular solve, per step & C1 & 6.7\,ms\\
BE on CPU (28 cores, PARDISO), per step & C1 & 1.3\,ms\\
\bottomrule
\end{tabular}}
\end{table}

Three results deserve comment. (i) The time-domain error is set by the imaginary-axis behaviour of
the fit: the real-axis fit is excellent where it is sampled ($10^{-4}$ relative) and still
$330\times$ worse in time. (ii) The basis change is what makes compression possible at all on large
grids; with the earlier log-spaced poles it already reduces the C2 operator from 5.05\,GB (FP32, threshold
relative to $Z_0$) to 0.48\,GB at comparable added error (10.4 versus 7.9\,\textmu V). (iii) The precision rule is a stated derivation, not a sweep: one constant, calibrated on two
designs, selects the FP32 terms on all designs and leaves 1.9--4.6\,\textmu V of margin to the gate on C1--C3.

\subsection{Offline cost and amortization}
\label{sec:exp:offline}
\spx{} moves work offline. The builder takes 68\,s (C1), 152\,s (C2) and 222\,s (C3) on 16 CPU
cores, 110--363\,s for C6--C8, 23 min for C4 on 6 threads, and 3.6--6.5\,min per ibmpg grid on 8
threads including vector fitting. Relative to a multi-threaded TR transient, the build pays for
itself after about 19 (C1), 3.4 (C2) and 2.6 (C3) transients; relative to cuDSS TR on the A100, after
about 66, 17 and 14. Uses that repeat the transient---ECO loops, what-if studies of activity, vector
sweeps, or a timing--IR fixed point---run tens to thousands of transients on one design.

The cost grows with the readout set. On C1, going from 64 readouts to all 14{,}151 cell rails to all
70{,}088 nodes raises the build from 4.8\,s to 91\,s to 222\,s and the device operator from 7\,MB to
0.36\,GB to 0.58\,GB, while the online time rises only from 34\,ms to 48\,ms to 62\,ms (RTX~5090), because
the state kernel, which is independent of the readouts, dominates. All-node readout on C1 is still
11$\times$ more accurate than TR at $h$. For the larger designs we have not built all-cell-rail
operators; for C2 (129{,}115 rails) we estimate 27\,min on 16 cores with a source-side build that we
have not implemented, and about 34\,GB of device memory.

\section{Related work}
\label{sec:related}
\emph{Transient solvers and MOR.} Fixed-step BE/TR with a single sparse factorization is the
reference practice~\cite{ho1975mna,su2003decap,li2012tau}. Krylov MOR~\cite{odabasioglu1998prima}
grows with the port count; excitation-dependent MOR~\cite{wang2000eks,li2008etbr,li2009varetbr}
and parametric MOR~\cite{li2005pmor} fold inputs or parameters into the basis and must be rebuilt
or enlarged when they change. PACT~\cite{kerns1997pact} is the closest precedent for shared
poles: it keeps the poles of a multiport RC network below a cut-off and emits a reduced netlist.
\spx{} differs in obtaining poles by fitting frequency samples, never forming an eigendecomposition,
treating every current source as a port ($10^4$--$10^5$), and evaluating the model as a compressed
diagonal state space on a GPU.

\emph{Exponential integrators.} MATEX~\cite{zhuang2014matex,weng2012mexp},
R-MATEX~\cite{zhuang2016rmatex}, EI-MOR~\cite{wang2022eimor} and the back-scaling
method~\cite{bai2023backscaling} propagate the full state with Krylov approximations of the matrix
exponential; EI-PIT~\cite{zhou2024eipit} is parallel in time by generating excitation subspaces for
different time points independently. \spx{} uses the same exact-propagation principle but on scalar
pole states, so no Krylov process or sparse solve runs during the transient; in exchange it is exact
only up to the fit and compression tolerance, and only at the chosen readouts.

\emph{Convolution.} Precomputed impulse responses~\cite{pant2004stochastic} remove the recursion but
store a truncated kernel per pair. The pole--residue form is the recursive-convolution view used for
interconnect~\cite{lin1992recursive} and for vector-fitted macromodels~\cite{gustavsen1999vf}: cost
per source becomes $O(P)$ instead of $O(D)$, and the slow tail is represented by the slowest pole
rather than truncated.

\emph{GPU and parallel PDN solvers.} GPU work has accelerated the per-step
solve~\cite{feng2008gpumg,shi2009gpupoisson,feng2010gpumgpcg,feng2011gpu,liu2013gpugmres,daloukas2016fft};
recent methods use parallel AMG~\cite{li2022espsim}, sparsification and randomized
preconditioners~\cite{liu2023pgrass,liu2024powerrchol,liu2023reduction,yuan2025dygrass}, or embed IR
engines in placement~\cite{lin2026irplace}. To our knowledge, none casts the transient as dense
matrix products; \spx{} performs all sparse work offline.

\emph{Incremental analysis.} Hierarchical macromodels~\cite{zhao2002hier}, incremental
re-simulation~\cite{ho2014incremental,lee2017intrasim} and recent ECO flows~\cite{hu2026ireco}
re-run a (partial) transient per ECO. The low-rank update identity itself is
classical~\cite{woodbury1950,hager1989updating,alsac1983compensation}; our contribution is to apply it
at the frequency samples that define a shared-pole model, so an ECO costs a few small dense solves per
sample and a GEMM, independent of the horizon.

\emph{Learned predictors.} CNN and graph models predict static or dynamic IR maps from power and PDN
feature
maps~\cite{xie2020powernet,chhabria2021iredge,chhabria2021mavirec,kwon2022runet,zhao2025pdnnet,zhu2026irhunter,kadagala2023contest,liu2024cgunet,ho2019incpird,lee2025realtime}
with millivolt-level error, trained on solver labels~\cite{chai2023circuitnet}. \spx{} is a training-free
solver with microvolt error and could serve as their label generator.

\emph{Origins of the tools we borrow.} Vector fitting comes from power-system
macromodeling~\cite{gustavsen1999vf,gustavsen2006relaxed,grivet2016passive}; Zolotarev-type rational
approximation theory~\cite{zolotarev1877,beckermann2017singular,nakatsukasa2016zolo} explains why
few poles suffice; the per-source states are exactly a diagonal linear state-space model as in recent
sequence models~\cite{gu2022s4,gupta2022dss,gu2022s4d,smith2023s5,dao2024mamba2}, computed by parallel
scans~\cite{blelloch1989scans,martin2018parallelizing}; hierarchical and block low-rank
matrices~\cite{hackbusch1999hmatrix,bebendorf2000aca,amestoy2015blr,amestoy2023mpblr,zampini2022h2opus}
and TSQR~\cite{demmel2012tsqr} come from numerical linear algebra; the precision arguments follow
mixed-precision practice~\cite{haidar2018tensorcore,higham2022mixed,ootomo2022tensorcore}. We do not
claim any of these tools; we claim their combination for full-chip dynamic IR, the numerical fixes
that make it work at $10^5$ ports, and the evaluation.

\section{Limitations}
\label{sec:limits}
\emph{Offline cost.} The operator must be built per design and readout set; for a single transient
a direct solver is cheaper. Building operators for all cell rails of the larger designs is not done.
\emph{Inputs.} Currents are inputs; this paper does not close the timing--IR loop, and our current
waveforms are estimated rather than simulated. The package is resistive; real flip-chip packages
add inductance, which the RLC path supports but which we have only evaluated on the IBM grids.
\emph{Parameters per design.} The compression tolerance is chosen per design by a gate against
the dense operator, and the 10.5\,\textmu V gate sits close to the achieved added error on C2.
\emph{ECO scope.} Edits touching thousands of nodes escalate to re-simulation; ECOs that add new
nodes are handled only in theory; the resident data of the bilinear-form path on ibmpg3t--6t
(135--205\,GB) exceeds our host memory, so those sessions run in a batch mode whose per-ECO times
we estimate from measured per-sample costs.
\emph{Comparison.} CPU baselines ran on shared machines and mostly single-threaded in the ECO
sessions; the commercial tools solve slightly different problems; and reference uncertainty on
C8 and ibmpg3t is comparable to the \spx{} error, so accuracy claims on those two designs are
``within the reference''.

\section{Conclusion}
Dynamic IR drop does not need time stepping. Because the PDN is linear, short-memoried and
shares one spectrum across all source--readout pairs, time can be compressed into a few shared
poles while space is kept, so that a full-chip transient becomes closed-form scalar recurrences
followed by dense matrix products. Making this practical required three numerical ingredients---fits
on the imaginary axis, an orthonormal state basis and a derived mixed-precision rule for block
low-rank residues---and an exact frequency-sample Woodbury update for ECOs. On twelve designs and
against seventeen baselines, the resulting solver is the fastest on every design, more accurate
than every baseline within two orders of magnitude of its runtime, and one to three orders of
magnitude faster in ECO sessions. Natural next steps are an all-rail build for the largest designs,
inductive packages, and coupling with GPU timing analysis so that the timing--IR fixed point runs
entirely on device.

\bibliographystyle{IEEEtran}
\bibliography{refs}

\appendix
\section{Full comparison tables}
\label{app:full}
The two tables on the next page list every method on every design,
including the columns omitted from Tables~\ref{tab:mainA} and~\ref{tab:mainB} and all footnotes on
configurations, failures and the commercial tools.
\phantomsection\label{tab:fullA}\phantomsection\label{tab:fullB}


\section*{Supplementary material}

# Full-chip dynamic IR drop: SPX vs. published methods and commercial tools, each at its standard configuration

Every baseline runs once at the default setting of its paper / tool manual (frozen before any result). Errors vs. the reference solution $R^*$ (Richardson-extrapolated fine-step trapezoidal). Time ratio = baseline time ÷ SPX time (A100). SPX itself is not tuned per design.

## Table A — full-chip transient

cell: time (time ÷ SPX time) / error vs. $R^*$ in µV (error ÷ $R^*$ peak drop)

| | | **Published CPU methods** | | | | | | | | | | |
|---|---|---|---|---|---|---|---|---|---|---|---|---|
| Design<br>(nodes) | SPX | TR h<br>(PARDISO) | BE h<br>(PARDISO) | R-MATEX | EI-PIT | InTraSim | PMOR<br>(DATE'05) | PRIMA | ETBR | EKS | varETBR | Zhao02 |
| **C1 AES**<br>ASAP7 69k | **58.4 ms**<br>4.12 µV (8e-3%) | 3.57 s (61×)<br>17.6 µV (0.036%) | 3.72 s (64×)<br>158 µV (0.32%) | **62.7 s (1,074×)**<br>**0.064 µV (1e-4%)** | 84.7 s (1,449×)<br>457 µV (0.93%) | 14.1 s (241×)<br>17.6 µV (0.036%) | **>7,016 s**<br>stopped (budget) | 1,438 s (24,623×)<br>158 µV (0.32%) | 208 s (3,566×)<br>7,285 µV (15%) | 700 ms (12×)<br>10,240 µV (21%) | 17.3 s (296×)<br>24,538 µV (50%) | 18.9 s (323×)<br>158 µV (0.32%) |
| **C2 CVA6**<br>ASAP7 666k | **339 ms**<br>6.39 µV (7e-3%) | 44.5 s (131×)<br>72.1 µV (0.077%) | 42.1 s (124×)<br>809 µV (0.87%) | **2,321 s (6,845×)**<br>**0.18 µV (2e-4%)** | 759 s (2,239×)<br>4,032 µV (4.3%) | 424 s (1,251×)<br>72.1 µV (0.077%) | **out of memory**<br>needs 607 GB | **out of memory**<br>needs ≈242 GB | 2,900 s (8,554×)<br>24,115 µV (26%) | 8.6 s (25×)<br>71,021 µV (76%) | 203 s (598×)<br>43,161 µV (46%) | 296 s (874×)<br>809 µV (0.87%) |
| **C3 SweRV**<br>ASAP7 1.03M | **776 ms**<br>5.46 µV (4e-3%) | 85.4 s (110×)<br>65.5 µV (0.046%) | 94.6 s (122×)<br>881 µV (0.62%) | **3,955 s (5,097×)**<br>**0.64 µV (4e-4%)** | 1,374 s (1,771×)<br>8,471 µV (5.9%) | 655 s (844×)<br>65.5 µV (0.046%) | **out of memory**<br>needs 1.29 TB | **out of memory**<br>needs ≈516 GB | 41.5 s (53×)<br>71,382 µV[r] (50%) | 11.9 s (15×)<br>70,798 µV (50%) | 300 s (387×)<br>1.42e5 µV (100%) | 485 s (625×)<br>881 µV (0.62%) |
| **C4 CVA6 2×2**<br>tiled 2.66M | **1.04 s**<br>9.09 µV (1e-2%) | 160 s (154×)<br>72.1 µV (0.078%) | 136 s (131×)<br>820 µV (0.88%) | **7,659 s (7,386×)**<br>**0.18 µV (2e-4%)** | 3,480 s (3,356×)<br>3,464 µV (3.7%) | **out of memory**<br>needs ≈140 GB | **out of memory**<br>needs >2.4 TB | **out of memory**<br>needs ≥0.96 TB | 64.7 s (62×)<br>36,932 µV[r] (40%) | 18 s (17×)<br>71,242 µV (77%) | 406 s (392×)<br>43,210 µV (46%) | 1,202 s (1,159×)<br>820 µV (0.88%) |
| **ibmpg2t**<br>RLC 164k | **24 ms**<br>0.13 µV (5e-5%) | 4.2 s (175×)<br>1.14 µV (4e-4%) | 17.5 s (729×)<br>1,740 µV (0.6%) | 18.3 s (762×)<br>4.03 µV (1e-3%) | 69.1 s (2,878×)<br>1.31e5 µV (45%) | 63 s (2,625×)<br>1.14 µV (4e-4%) | 5.06 s (211×)<br>41,613 µV (14%) | 2.51 s (105×)<br>1.96e5 µV (67%) | 135 s (5,625×)<br>32,734 µV (11%) | 1.5 s (62×)<br>1.81e5 µV (62%) | **not applicable**<br>RC-only method | **not applicable**<br>RC-only method |
| **ibmpg3t**<br>RLC 1.04M | **94.5 ms**<br>1.6 µV[u] (6e-4%) | 29.8 s (315×)<br>3.49 µV (1e-3%) | 97.4 s (1,031×)<br>1,756 µV (0.67%) | 521 s (5,517×)<br>534 µV (0.2%) | 922 s (9,762×)<br>35,965 µV (14%) | 422 s (4,466×)<br>3.38 µV (1e-3%) | 38.7 s (409×)<br>81,876 µV (31%) | 18 s (190×)<br>1.92e5 µV (73%) | 25.7 s (272×)<br>58,898 µV[r] (22%) | 11 s (116×)<br>1.94e5 µV (74%) | **not applicable**<br>RC-only method | **not applicable**<br>RC-only method |
| **ibmpg4t**<br>RLC 1.21M | **126 ms**<br>0.005 µV (3e-6%) | 34.9 s (278×)<br>37.2 µV (0.027%) | 116 s (925×)<br>3,086 µV (2.3%) | 90.6 s (722×)<br>0.01 µV (7e-6%) | 678 s (5,399×)<br>3,664 µV (2.7%) | 491 s (3,912×)<br>37.2 µV (0.027%) | 11.9 s (95×)<br>33,607 µV (25%) | 10.7 s (85×)<br>**1.54e5 µV (113%)** | 35 s (279×)<br>3,009 µV[r] (2.2%) | 13 s (104×)<br>8,425 µV (6.2%) | **not applicable**<br>RC-only method | **not applicable**<br>RC-only method |
| **ibmpg5t**<br>RLC 1.01M | **208 ms**<br>0.028 µV (1e-5%) | 29.6 s (142×)<br>3.5 µV (2e-3%) | 108 s (517×)<br>983 µV (0.43%) | 193 s (928×)<br>0.028 µV (1e-5%) | 373 s (1,794×)<br>49,510 µV (22%) | 321 s (1,545×)<br>3.5 µV (2e-3%) | 36.3 s (175×)<br>22,407 µV (9.9%) | 11.7 s (56×)<br>1.84e5 µV (81%) | 3,067 s (14,758×)<br>4,415 µV (2%) | 8.7 s (42×)<br>1.46e5 µV (64%) | **not applicable**<br>RC-only method | **not applicable**<br>RC-only method |
| **ibmpg6t**<br>RLC 1.53M | **360 ms**<br>0.048 µV (2e-5%) | 46.1 s (128×)<br>1.82 µV (8e-4%) | 194 s (539×)<br>1,169 µV (0.52%) | 281 s (779×)<br>0.43 µV (2e-4%) | 556 s (1,544×)<br>40,198 µV (18%) | 514 s (1,426×)<br>1.82 µV (8e-4%) | 54.4 s (151×)<br>27,142 µV (12%) | 18 s (50×)<br>1.53e5 µV (68%) | 2,887 s (8,011×)<br>6,713 µV (3%) | 14 s (39×)<br>1.68e5 µV (75%) | **not applicable**<br>RC-only method | **not applicable**<br>RC-only method |
| **C6 IBEX**<br>Nangate45 51k | **1.27 s**<br>3.48 µV (1e-3%) | 8.6 s (6.7×)<br>360 µV (0.11%) | 8.4 s (6.6×)<br>4,603 µV (1.3%) | **287 s (225×)**<br>**2.98 µV (9e-4%)** | 502 s (393×)<br>2,492 µV (0.73%) | 81.6 s (64×)<br>360 µV (0.11%) | **out of memory**<br>needs 133 GB | **>7,014 s**<br>stopped (budget) | 40.4 s (32×)<br>1.95e5 µV[r] (57%) | 3.2 s (2.5×)<br>1.97e5 µV (58%) | 344 s (270×)<br>1.4e5 µV (41%) | 62.1 s (49×)<br>4,603 µV (1.3%) |
| **C7 AES**<br>Nangate45 57k | **467 ms**<br>3.01 µV (1e-3%) | 3.1 s (6.6×)<br>572 µV (0.21%) | 3.3 s (7.1×)<br>4,177 µV (1.5%) | **120 s (258×)**<br>**2.43 µV (9e-4%)** | 226 s (484×)<br>1,613 µV (0.59%) | 26.6 s (57×)<br>572 µV (0.21%) | **out of memory**<br>needs >100 GB | 9,228 s (19,761×)<br>4,177 µV (1.5%) | 2,966 s (6,351×)<br>2.33e5 µV (85%) | 1 s (2.1×)<br>2.29e5 µV (84%) | 82.1 s (176×)<br>1.97e5 µV (72%) | 33.4 s (71×)<br>4,177 µV (1.5%) |
| **C8 JPEG**<br>sky130 199k | **659 ms**<br>1.59 µV[u] (0.014%) | 26.3 s (40×)<br>11.9 µV (0.11%) | 26.7 s (41×)<br>27.8 µV (0.25%) | **17,088 s (25,930×)**<br>**1.66 µV[u] (0.015%)** | 989 s (1,500×)<br>13.7 µV (0.12%) | 255 s (387×)<br>11.9 µV (0.11%) | **out of memory**<br>needs 492 GB | **out of memory**<br>needs 197 GB | 98.5 s (149×)<br>4,932 µV[r] (44%) | 6.8 s (10×)<br>5,238 µV (47%) | 1,013 s (1,538×)<br>4,880 µV (43%) | 310 s (470×)<br>27.8 µV (0.25%) |

| | **GPU solvers (A100)** | | | | **Commercial** | |
|---|---|---|---|---|---|---|
| Design<br>(nodes) | cuDSS<br>TR h | AmgX<br>PCG | IC0<br>PCG | IR-CONV | Voltus<br>23.10 | RedHawk<br>2021 |
| **C1 AES**<br>ASAP7 69k | 1.09 s (19×)<br>17.6 µV (0.036%) | 10.8 s (185×)<br>17.6 µV[n] (0.036%) | 48.4 s (829×)<br>17.6 µV (0.036%) | **out of GPU memory**<br>needs ≈101 GB | 48.4 s (829×)<br>3,788 µV[¶] (12%) | 29.8 s (510×)<br>45,900 µV[§] (94%) |
| **C2 CVA6**<br>ASAP7 666k | 9.12 s (27×)<br>72.1 µV (0.077%) | 55.3 s (163×)<br>72.2 µV (0.077%) | 407 s (1,201×)<br>72.1 µV (0.077%) | **out of GPU memory**<br>needs ≈820 GB | 166 s (488×)<br>5,818 µV[¶] (7.2%) | 82.9 s (245×)<br>72,300 µV[§] (78%) |
| **C3 SweRV**<br>ASAP7 1.03M | 17.1 s (22×)<br>65.5 µV (0.046%) | 83.2 s (107×)<br>66.3 µV (0.046%) | 1,605 s (2,068×)<br>65.5 µV (0.046%) | **out of GPU memory**<br>needs ≈930 GB | 252 s (325×)<br>5,841 µV[¶] (6.1%) | 149 s (192×)<br>1.4e5 µV[§] (98%) |
| **C4 CVA6 2×2**<br>tiled 2.66M | 26.5 s (26×)<br>72.1 µV (0.078%) | 130 s (125×)<br>72.1 µV (0.077%) | 741 s (714×)<br>72.1 µV (0.078%) | **out of GPU memory**<br>needs >820 GB | 540 s (521×)<br>5,818 µV[¶] (7.2%) | 200 s (193×)<br>88,230 µV[§] (95%) |
| **ibmpg2t**<br>RLC 164k | 1.47 s (61×)<br>1.14 µV (4e-4%) | 46 s (1,918×)<br>145 µV (0.05%) | 153 s (6,376×)<br>2.75 µV[n] (9e-4%) | 378 ms[e] (16×)<br>1.14 µV[a] (4e-4%) | **no layout**<br>SPICE grid only | **no layout**<br>SPICE grid only |
| **ibmpg3t**<br>RLC 1.04M | 6.69 s (71×)<br>3.36 µV (1e-3%) | 1,621 s (17,150×)<br>**7.22e21 µV (diverged** | 423 s (4,474×)<br>48,419 µV[n] (18%) | **out of GPU memory**<br>needs 103 GB | **no layout**<br>SPICE grid only | **no layout**<br>SPICE grid only |
| **ibmpg4t**<br>RLC 1.21M | 7 s (56×)<br>37.2 µV (0.027%) | 1,442 s (11,492×)<br>309 µV[n] (0.23%) | 337 s (2,687×)<br>1.11e5 µV[n] (82%) | **out of GPU memory**<br>needs 136 GB | **no layout**<br>SPICE grid only | **no layout**<br>SPICE grid only |
| **ibmpg5t**<br>RLC 1.01M | 5.4 s (26×)<br>3.5 µV (2e-3%) | 124 s (598×)<br>103 µV (0.046%) | 277 s (1,333×)<br>72,546 µV[n] (32%) | **out of GPU memory**<br>needs 242 GB | **no layout**<br>SPICE grid only | **no layout**<br>SPICE grid only |
| **ibmpg6t**<br>RLC 1.53M | 6.88 s (19×)<br>1.82 µV (8e-4%) | 150 s (417×)<br>140 µV[n] (0.063%) | 459 s (1,275×)<br>22,879 µV[n] (10%) | **out of GPU memory**<br>needs 390 GB | **no layout**<br>SPICE grid only | **no layout**<br>SPICE grid only |
| **C6 IBEX**<br>Nangate45 51k | 6.78 s (5.3×)<br>360 µV (0.11%) | 141 s (111×)<br>360 µV (0.11%) | 267 s (209×)<br>360 µV (0.11%) | **out of GPU memory**<br>needs 3.9 TB | 121 s (95×)<br>29,320 µV[¶] (5.2%) | 54.2 s (43×)<br>1.51e5 µV[§] (44%) |
| **C7 AES**<br>Nangate45 57k | 2.44 s (5.2×)<br>572 µV (0.21%) | 55.7 s (119×)<br>572 µV (0.21%) | 113 s (241×)<br>572 µV (0.21%) | **out of GPU memory**<br>needs 3.1 TB | 68.2 s (146×)<br>8,270 µV[¶] (2.9%) | 34.6 s (74×)<br>2.42e5 µV[§] (89%) |
| **C8 JPEG**<br>sky130 199k | 13.7 s (21×)<br>11.9 µV (0.11%) | 461 s (700×)<br>11.9 µV[n] (0.11%) | 1,976 s (2,999×)<br>50.6 µV[n] (0.45%) | **out of GPU memory**<br>needs 1.9 TB | **no 5-layer QRC**<br>tech file mismatch | 928 s (1,409×)<br>6,509 µV[§] (58%) |

## Table B — ECO sessions (pass rule unchanged: $err_{tot}$ ≤1 %, $err_{\Delta}$ ≤5 % with 10 µV floor, peak time ≤max(1 ps, 2h))

cell: passed / tested, total session time

| | | | **Published baselines (CPU, 1 thread)** | | | | | | | | | **Commercial (full re-run per ECO)** | |
|---|---|---|---|---|---|---|---|---|---|---|---|---|---|
| Design<br>(test ECOs) | SPX-ECO | speedup vs.<br>fastest all-pass | FULL-BE<br>re-sim | PMOR<br>(DATE'05) | InTraSim | Zhao02 | MATEX<br>(R-MATEX) | PRIMA | EKS | ETBR | varETBR | Voltus<br>23.10 | RedHawk<br>2021 |
| **C1 AES**<br>90 | **90/90**<br>2.14 s | **336×**<br>vs FULL-BE | **90/90**<br>**720 s** | **>5,400 s**<br>offline timeout | 29/90<br>73.6 s | 90/90<br>1,258 s | 90/90<br>9,267 s | 30/30[†]<br>47,786 s | **0/90**<br>44.8 s | **0/90**<br>219 s | **0/90**<br>402 s | **0/90**[¶]<br>4,132 s | 16–39 min/ECO<br>not judged[§] |
| **C2 CVA6**<br>90 | **90/90**<br>5.96 s | **3,825×**<br>vs FULL-BE | **90/90**<br>**22,797 s** | **out of memory**<br>needs 607 GB | 74/90<br>1,580 s | 90/90<br>33,041 s | 10/10[○]<br>28,501 s | **out of memory**<br>needs ≈242 GB | **0/90**<br>490 s | **0/90**<br>2,314 s | **0/90**<br>3,579 s | **0/10**[○][¶]<br>1,772 s | 52–58 s/ECO<br>not judged[§] |
| **C3 SweRV**<br>90 | **86/90**[⋆]<br>606 s | **61×**<br>vs FULL-BE | **90/90**<br>**36,986 s** | **out of memory**<br>needs 1.29 TB | 69/90<br>3,189 s | 90/90<br>40,338 s | 10/10[○]<br>38,136 s | **out of memory**<br>needs ≈516 GB | **0/90**<br>869 s | **0/90**<br>4,339 s | **0/90**<br>7,669 s | **0/10**[○][¶]<br>1,972 s | 116–122 s/ECO<br>not judged[§] |
| **C4 CVA6 2×2**<br>20 | **20/20**<br>164 s (CPU 4t) | **105×**<br>vs FULL-BE | **20/20**<br>**17,294 s** | **out of memory**<br>needs >2.4 TB | **out of memory**<br>needs ≈140 GB | **out of memory**<br>needs 110–140 GB | 5/5[○]<br>39,146 s | **out of memory**<br>needs ≥0.96 TB | **0/20**<br>468 s | **0/20**<br>1,674 s | **0/20**<br>3,735 s | **0/3**[○][¶]<br>1,528 s | 167–173 s/ECO<br>not judged[§] |
| **ibmpg2t**<br>90 | **85/90**<br>4.48 s (1t) | **592×**<br>vs FULL-BE | **90/90**<br>**2,654 s** | **0/90**<br>31.9 s | 20/90<br>234 s | **not applicable**<br>RC-only method | 74/90<br>2,959 s | **0/90**<br>191 s | **0/90**<br>147 s | **0/90**<br>332 s | **not applicable**<br>RC-only method | **no layout**<br>SPICE grid only | **no layout**<br>SPICE grid only |
| **ibmpg3t**<br>10 | **10/10**<br>3.21 s (1t) | **767×**<br>vs FULL-BE | **10/10**<br>**2,462 s** | **0/10**<br>31.7 s | 2/10<br>129 s | **not applicable**<br>RC-only method | 10/10<br>6,745 s | **0/10**<br>196 s | **0/10**<br>91 s | **0/10**<br>280 s | **not applicable**<br>RC-only method | **no layout**<br>SPICE grid only | **no layout**<br>SPICE grid only |
| **ibmpg4t**<br>10 | **8/10**<br>4.39 s (1t) | **810×**<br>vs FULL-BE | **10/10**<br>**3,556 s** | **0/10**<br>35.2 s | 3/10<br>158 s | **not applicable**<br>RC-only method | 8/10<br>1,906 s | **0/10**<br>108 s | **0/10**<br>117 s | **0/10**<br>342 s | **not applicable**<br>RC-only method | **no layout**<br>SPICE grid only | **no layout**<br>SPICE grid only |
| **ibmpg5t**<br>10 | **10/10**<br>1.16 s (1t) | **1,761×**<br>vs FULL-BE | **10/10**<br>**2,042 s** | **0/10**<br>8.5 s | 5/10<br>101 s | **not applicable**<br>RC-only method | 10/10<br>2,515 s | **0/10**<br>166 s | **0/10**<br>71.3 s | **0/10**<br>161 s | **not applicable**<br>RC-only method | **no layout**<br>SPICE grid only | **no layout**<br>SPICE grid only |
| **ibmpg6t**<br>10 | **10/10**<br>0.92 s (1t) | **3,796×**<br>vs MATEX | 10/10<br>3,679 s | **0/10**<br>46 s | 8/10<br>143 s | **not applicable**<br>RC-only method | **10/10**<br>**3,493 s** | **0/10**<br>261 s | **0/10**<br>114 s | **0/10**<br>238 s | **not applicable**<br>RC-only method | **no layout**<br>SPICE grid only | **no layout**<br>SPICE grid only |
| **C6 IBEX**<br>90 | **90/90**<br>15.4 s | **199×**<br>vs FULL-BE | **90/90**<br>**3,063 s** | **out of memory**<br>needs 133 GB | 26/90<br>437 s | 90/90[‡]<br>5,708 s | 90/90<br>27,895 s | **>7,449 s/ECO**<br>stopped (budget) | **0/90**<br>142 s | **0/90**<br>3,570 s | **0/41**<br>7,622 s | **0/10**[○][¶]<br>1,285 s | 39–40 s/ECO<br>not judged[§] |
| **C7 AES**<br>90 | **85/90**<br>7.31 s | **140×**<br>vs FULL-BE | **90/90**<br>**1,026 s** | **too slow**<br>est. 1.5–3 h/ECO | 19/90<br>171 s | 90/90<br>2,064 s | 89/90<br>12,828 s | **not run**<br>est. 1.7–3 h/ECO | **0/90**<br>52 s | **0/90**<br>735 s | **0/90**<br>2,280 s | **0/10**[○][¶]<br>576 s | 17–19 s/ECO<br>not judged[§] |
| **C8 JPEG**<br>10 | **10/10**<br>6.81 s | **162×**<br>vs FULL-BE | **10/10**<br>**1,102 s** | **out of memory**<br>needs 492 GB | 9/10<br>126 s | 10/10<br>2,041 s | **>8,336 s**<br>stopped (budget) | **out of memory**<br>needs 197 GB | **0/10**<br>59.8 s | **0/10**<br>1,340 s | **>7,500 s**<br>timeout | – | 301–313 s/ECO<br>not judged[§] |

**Legend.** **SPX (ours)** | **fastest baseline at SPX accuracy / fastest all-pass** | error ≤ SPX error / passes all | partial pass | error > SPX error | different problem

**failure**: *timeout* = run limit hit (time shown is the limit); *stopped (budget)* = killed at the CPU-hour budget, not infeasible; *out of (GPU) memory* = needs more than the 100 GB host / 80 GB A100 limit (amount = estimate from the method's own size rule); *diverged* / bold red = error > 100 % of the peak drop or not finite; *not applicable* = RC-only method on an RLC grid; *no layout* = ibmpg is a SPICE grid without DEF/LEF; *not run* = no result yet. – = not run.

[e] estimate; [a] accuracy assumed = TR h (same kernel); [n] some solves stopped at the iteration cap (not converged); [r] ETBR reproduction (author binary timed out); [u] within $R^*$ uncertainty (C8 10.6 µV, ibmpg3t ≈1 µV), counted as SPX accuracy.

**Notes. Standard configs** (frozen before any result): TR/BE at the design step h (MKL PARDISO, 6–16 threads); R-MATEX $\varepsilon$ 1e-6 (1 thread); EI-PIT tol 1e-3 (8 threads); InTraSim $\varepsilon_r$ 1e-3 (Table A = its base transient); PMOR = original Li et al. DATE'05, k 4; PRIMA n 2; ETBR q 6 / author binary `-fast`; EKS q 10; varETBR (50, 10); Zhao02 K = N/6000; cuDSS, AmgX (2.4.0 shipped `PCG_AGGREGATION_JACOBI.json`, 1e-4 / 1000 it.) and IC0-PCG (1e-6 / 100 it.) all TR h FP64. Other columns 1 thread. CPU = Xeon 6348, shared machine; Table B baseline sessions ran concurrently (up to 2.5× slower than quiet). A100-SXM4-80GB, block valid if foreign SM load ≤10 %. ETBR column: author binary where it finished (C1, C2, C7, ibmpg2t/5t/6t), else reproduction. cuDSS BE h (same accuracy as BE h, 1.1–26 s) and AmgX at 1e-6 / 100 iterations are omitted (AmgX on ibmpg3t still diverges). Peak drops: C1 48.9, C2 93.2, C3 143, C4 93.1, ibmpg2t–6t 292 / 264 / 136 / 226 / 223, C6 342, C7 274, C8 11.3 mV. [¶] **Voltus** can only use its own Quantus R; it is scored on an R-aligned variant of each design (Quantus R, cell cap = 0) against that variant's own $R^*$ (peaks 31.4 / 80.8 / 95.8 / 80.8 / 565 / 289 mV for C1–C4, C6, C7). Default hd, 0.5 ps, cluster_via_size 25. cl 4 rows: C1 317, C2 549, C3 2,940, C4 2,119, C6 32,040, C7 8,530 µV. Its residual error comes from Voltus' local via model, not from the current import. C8: the only public sky130 Quantus file is a 9-layer stack. Table B: Voltus base error is already >1 % so no ECO can pass; it tracks ECO deltas well (C1 cl 4: 66 of 72 resolvable ECOs $err_{\Delta}$ ≤5 %). Voltus 23.10 has no incremental ECO solve: every ECO is a full re-run. C3, C4 variants: no variant reference built; 0 pass by base error alone. [§] **RedHawk** has no per-instance waveform import: vectorless mode uses its own current model (static grid matches ours: P99 ≤1.5 % on C6–C8, 16 % on C4 stitches); C1–C3 16–64 threads, C4/C6–C8 8 threads (C8 run during heavy disk load). Table B: same-session via delete + re-extraction + full dynamic re-sim, 3 ECOs per design, time only; C8 via deletes are below its 1 µV report resolution. [○] Reduced test set: MATEX C2/C3 first 10, C4 5 ECOs; Voltus C2/C3/C6/C7 ECO 10–19, C4 ECO 10–12. [†] PRIMA C1: first 30 test ECOs. [‡] Zhao02 C6: 80 archived + 10 new ECOs. [⋆] C3: SPX-ECO CPU driver (7 threads), all 90 test ECOs; the 4 misses (ECO 27/47/55/84, one site) exceed $err_{\Delta}$ 5 % vs. BE gold by 0.94 points at $\Delta Y$ 11.6 µV (just above the 10 µV floor) and have no TR h/4 gold; on ECO 10–19 the A100 driver passes 10/10 in 2.97 s. Table B gold: BE h or TR h/4; C3 ECO 20–99 and C4 ECO 15–29 judged against BE h only. SPX-ECO A100 except C4 (CPU 4 threads) and ibmpg (1 thread).



\end{document}